\documentclass[12pt,oneside]{article}

\usepackage{cite}
\usepackage{acronym}
\usepackage{enumerate}  
\usepackage{a4wide}
\usepackage[left=2.5cm, right=2.5cm, top=2.5cm, bottom=2.5cm]{geometry}
\usepackage{fancyhdr}
\usepackage{graphicx}
\usepackage{palatino}
\usepackage{blindtext}
\usepackage{multirow}
\usepackage{amsmath}
\usepackage{amssymb}
\usepackage{mathrsfs}
\usepackage{bbm}
\usepackage{ragged2e}

\usepackage[T1]{fontenc}
\usepackage[utf8]{inputenc}
\usepackage[bookmarks]{hyperref}
\usepackage[justification=centering]{caption}
\usepackage{csquotes}
\usepackage[ngerman]{cleveref}

\usepackage{tikz}
\usepackage{tikz-cd}
\usetikzlibrary{calc}
\usetikzlibrary{decorations.pathmorphing}
\tikzset{snake it/.style={decorate, decoration=snake}}
\usepackage{tikz-3dplot}
\usepackage{pgfmath}
\usetikzlibrary{shadings} 
\usetikzlibrary{3d}
\usepackage{pgfplots}

\newtheorem{theorem}{Theorem}[section]
\newtheorem{lemma}[theorem]{Lemma}
\newtheorem{definition}[theorem]{Definition}
\newtheorem{proposition}[theorem]{Proposition}

\newcommand{\qedsymbol}{\hfill\square}

\title{\parbox{\textwidth}{\centering 
Quantum Fields and their Relative Entropy \\ near Noncommutative Black Hole Horizons \\ in Spherically Symmetric Spacetimes}}
\author{Philipp Dorau$^{1,}$\footnote{\href{mailto:philipp.dorau@uni-leipzig.de}{philipp.dorau@uni-leipzig.de}}, $\quad\quad$ Albert Much$^{2,}$\footnote{\href{mailto:amuch@sharjah.ac.ae}{amuch@sharjah.ac.ae}}, $\quad\quad$ Rainer Verch$^{1,}$\footnote{\href{mailto:rainer.verch@mis.mpg.de}{rainer.verch@mis.mpg.de}}\\[0.42cm]
\begin{minipage}{0.92\textwidth}
\raggedright\small\textit{$^1$Institute for Theoretical Physics, Leipzig University, Br\"uderstr. 16, 04103 Leipzig, Germany}\\[0.12cm]
\textit{$^2$Quantum Information Research Group, Department of Applied Physics and Astronomy, College \\ $\,\,$ of Sciences, University of Sharjah, P.O. Box 27272, Sharjah, United Arab Emirates}
\end{minipage}}
\date{December 4, 2026}

\begin{document}

\maketitle

\begin{abstract} 
We introduce an algebraic deformation procedure to describe quantum field theory on partially noncommutative spherically symmetric spacetimes in regimes where Planck-scale effects are expected to become relevant. This procedure is based on the generalized Rieffel product and deforms the $2$-sphere into a noncommutative geometry determined by the sphere's Poisson structure and a real deformation parameter~$\theta$. In particular, we show that the resulting noncommutative $2$-sphere reproduces the characteristic coordinate commutation relations of Madore's fuzzy sphere. We then apply the procedure to the scaling limit of a free scalar quantum field theory towards a null geodesic congruence emanating from the future outer trapping horizon of a general spherically symmetric spacetime. Up to second order in $\theta$, the deformed two-point function exhibits mode-dependent corrections that rescale each angular momentum sector by a factor $P_l(\theta)$. Requiring positivity of the corresponding state imposes a finite angular momentum cutoff, thereby confining the spherically deformed theory to a limited angular resolution. Moreover, using modular theory, we compute the relative entropy between the deformed state and its coherent excitations, and show that it decomposes into separate angular momentum sectors weighted by factors $0<P_l(\theta) \leq 1$, meaning that coherent excitations with nontri\-vial angular dependence become less distinguishable from the reference state than in the undeformed theory. This also leads to mode-dependent quantum corrections to the proportionality between the relative entropy and the horizon area.
\end{abstract}

\newpage
\section{Introduction}\label{Introduction}
The conventional description of spacetime as a classical smooth manifold is expected to break down around the scale of the Planck length \cite{DFR:1995ncs,Hossenfelder:2013qg}. Therefore, when approaching these scales, a quantum formulation of spacetime itself is needed, e.g. in terms of a noncommutative geometry \cite{Hossenfelder:2013qg,Landi:1997ncg,DFR:1995ncs, BW:2007lncs,BDMP:2015qst}. In light of this, the study of microscopic strong curvature scenarios, such as Planck-scale black holes, provides a fruitful theoretical playground to gain insight into the quantum structure of spacetime. For a broader overview of black holes in noncommutative settings, we refer to \cite{Nicolini:2009qbh}. \\

One approach to constructing quantum field theories on noncommutative spacetimes is provided by warped convolutions \cite{BS:2008wcn, BLS:2011wcrd} and Rieffel deformations \cite{BLS:2011wcrd,Rieffel:1993defq}, which are a specific method of deformation quantization, based on a noncommutative but associative algebraic product that depends, among other things, on a real deformation parameter $\theta$. In particular, it was shown in \cite{GL:2007fields} that a Rieffel deformation of the algebra of observables of a QFT effectively implements the background geometry of Moyal-Weyl spacetime, i.e. the noncommutative generalization of Minkowski spacetime. A generalized Rieffel deformation, which is applicable to quantum field theories in curved backgrounds, has recently been proposed in \cite{Much:2021mdga,Much:2025genrd}, arguing that this generalized method effectively implements a curved noncommutative geometry. \\

In this work, we propose the \emph{spherical deformation}, a method based on the generalized Rieffel deformation, designed to provide a noncommutative description of the black hole horizon cross section as a Riemannian submanifold of the respective background spacetime of a given QFT. To formulate this rigorously, we restrict ourselves to an arbitrary spherically symmetric spacetime with the $2$-sphere $\mathbb{S}^2$ as a Riemannian submanifold. In this setting, we perform a partial generalized Rieffel deformation of the underlying algebra of observables, with respect to the spheres of symmetry of the background geometry, thereby effectively implementing a noncommutative geometry in the submanifold $\mathbb{S}^2$. \\

The incentive for constructing the spherical deformation originates in several results regarding the \emph{fuzzy sphere}\footnote{Not to be conflated with fuzzballs, see, e.g. \cite{Mathur:2005fuzz, RS:2019fuzz}, which, although developed for a similar purpose, originate from a very different theoretical framework.}, i.e. the noncommutative version of $\mathbb{S}^2$, for which the position operators satisfy the commutation relations of the Lie algebra $\mathfrak{su}(2)$, see \cite{Madore:1992fs}. Most importantly for this work, there are proposals to model the quantum behaviour of black hole horizons by means of the fuzzy sphere, to provide an effective description of black holes within a quantum theory of gravity, see \cite{Dolan:2005qbh,SheikhJabbari:2006fuzz}. Moreover, it has been suggested in \cite{Silva:2008fsbh} that the topology corresponding to the fuzzy sphere may offer a resolution of the black hole information loss paradox\footnote{This apparent paradox stems from the incompatibility of unitary time evolution in quantum theory and the prediction that black holes evaporate thermally, seemingly erasing any information about their initial state. It is often used as a central motivation for developing a full theory of quantum gravity. We refer to \cite{Hossenfelder:2013qg, Hawking:1976paradox, Page:1993paradox, Mathur:2009paradox} for a general overview.}. \\

Accordingly, we argue that in analogy to the flat case, a partial generalized Rieffel deformation with respect to $\mathbb{S}^2$ provides an effective implementation of the fuzzy sphere into the background spacetime of a free scalar QFT, in particular near a black hole horizon. This adds to previous related approaches to quantizing horizon geometries, such as \cite{MP:2010qh}, where a stationary, spherically symmetric Einstein-Klein-Gordon system is restricted to its Killing horizon, which is subsequently canonically quantized. More recently, and more closely related to the present work, the authors proposed an algebraic deformation method adapted to QFT on axisymmetric bifurcate Killing horizons \cite{DMV:2026axdef}, which is mathematically similar to the present work, although its physical interpretation is qualitatively different. \\

We begin this paper with two preliminary sections that serve as preparation for our analysis. In Section \ref{SecGeometricSetup}, we review the most important geometric properties of spherically symmetric spacetimes, followed by some key aspects of algebraic QFT in Section \ref{SecAQFT}, including a brief introduction to Tomita and Takesaki's \emph{modular theory}. In particular, we focus on the scaling limit of a Hadamard two-point function towards the outgoing null geodesic congruence emanating from the future outer trapping horizon (FOTH) of the considered spherically symmetric spacetime, see \cite{KPV:2021ea}. Lastly, following \cite{KPV:2021ea}, we recall how this scaling limit yields a local QFT near the corresponding null surface and how the relative entropy between a quasi-free state and its coherent excitations is computed. \\

In Section \ref{SecDeformations} we briefly review the theory of generalized Rieffel deformations, as proposed in \cite{Much:2021mdga,Much:2025genrd}, with particular emphasis on their implementation with respect to $\mathbb{S}^2$. In particular, we show the precise relation between the generalized Rieffel product and the noncommutative geometry of the fuzzy sphere in Section \ref{SecGeomS2}. Building on this result, our primary goal is to find correction terms to quantum field theoretical quantities, which arise due to the implementation of a (partially) noncommutative background. For the time being, we focus on additional contributions up to second order in the deformation parameter $\theta$, i.e. the regime where the generalized Rieffel product properly defines an \emph{associative} star product \cite{Much:2021mdga,Much:2025genrd}. \\

With this framework at hand, in Section \ref{SecSphericalDeformation}, we study the effect of a noncommutative spherical geometry on a QFT near the future outer trapping horizon of a general spherically symmetric spacetime. To this end, we apply a partial generalized Rieffel deformation with respect to $\mathbb{S}^2$ to the scaling-limit two-point function, which leaves its dependence on the affine null coordinate $U$ unaffected. This yields an explicit expression for the spherically deformed two-point function up to second order in the deformation parameter $\theta$, for which the angular momentum contributions are modified by mode-dependent factors $P_l(\theta)$ ($l\in\mathbb{N}_0$). Requiring positivity of the deformed two-point function furthermore imposes an angular momentum cutoff $L(\theta) < \infty$, thereby confining the spherically deformed theory to finitely many angular momentum sectors. \\

In Section \ref{SecDefRelEntResults}, we then compute the relative entropy between the quasi-free reference state defined in terms of the deformed two-point function and its coherent excitations. Up to second order in the deformation parameter $\theta$, the resulting relative entropy admits an angular momentum decomposition, whose individual contributions are weighted by the same mode-dependent factors $P_l(\theta)$. In particular, while the $l=0$ contribution remains invariant, higher angular momentum contributions are increasingly suppressed. For coherent excitations with nontrivial angular dependence, the relative entropy is therefore smaller than in the undeformed theory, implying that these excitations become less distinguishable from the reference state, which further reflects the limited angular resolution imposed by the finite angular momentum cutoff. Finally, we discuss the implications of our results for the area proportionality of the relative entropy (cf. \cite{KPV:2021ea}). More specifically, we find that the spherically deformed theory, up to quadratic order in $\theta$, exhibits mode-wise quantum corrections of the proportionality between the relative entropy and the horizon area.

\section{Spherically Symmetric Spacetime Geometry}\label{SecGeometricSetup}
The geometric setup considered in this work is a globally hyperbolic spherically symmetric spacetime manifold $\mathcal{M} \cong \mathcal{L} \times \mathbb{S}^2$, where $\mathcal{L}\cong\mathbb{R}^2$, together with the general metric line element
\begin{equation}
\label{GeneralizedVaidyaEddingtonFinkelsteinMetric}
ds^2 = -e^{-2\Phi(v,r)} \left( 1 - \frac{2M(v,r)}{r} \right) dv^2 + 2e^{-\Phi(v,r)} dvdr + r^2 \left( d\vartheta^2 + \sin^2(\vartheta) d\varphi^2 \right),
\end{equation}

\noindent which is given in terms of ingoing Eddington-Finkelstein-type coordinates $x = (v,r,\boldsymbol{\Omega})$. Here, $\boldsymbol{\Omega} = (\vartheta,\varphi)$ are angular coordinates on $\mathbb{S}^2$, $\Phi \in C^\infty(\mathcal{L})$ is an arbitrary smooth function on $\mathcal{L}$, and $M(v,r)$ is the quasi-local Misner-Sharp-Hernandez mass \cite{MS:1964mass,HM:1966mass}, see also \cite{AV:2010kt,FGB:2021ql}. \\

In general, the spacetime described by the metric \eqref{GeneralizedVaidyaEddingtonFinkelsteinMetric} is nonstationary, i.e. there does not necessarily exist a timelike Killing vector field. Nonetheless, due to its spherical symmetry\footnote{We would like to point out that spherical symmetry is not a necessary condition for the existence of Kodama vector fields. We refer to \cite{DV:2024kod, Kinoshita:2024kod} for discussions of more general situations.}, there exists a timelike vector field which gives rise to a weaker form of time translation symmetry, i.e. the covariant conservation of a quasi-local energy current, see \cite{Kodama:1980og, AV:2010kt}. This vector field is called the \emph{Kodama vector} and explicitly takes the form \cite{AV:2010kt,KPV:2021ea}
\begin{equation}
\label{KodamaVectorField}
k^a = e^{\Phi(v,r)} \left(\frac{\partial}{\partial v}\right)^a.
\end{equation}

For such a general, possibly dynamical, spacetime, the most adequate notion of a black hole horizon is given by the concept of a \emph{future outer trapping horizon}\footnote{We refer to \cite{Faraoni:2015horizons} for a comprehensive review of the different types of trapping horizons.} (FOTH). More precisely, the FOTH $\mathcal{H}$ of a general spherically symmetric spacetime is given by the hypersurface
\begin{equation}
\label{TrappingHorizon}
\mathcal{H} = \left.\left\lbrace (v,r,\boldsymbol{\Omega}) \in \mathcal{M} \; \right\vert \; r = 2M(v,r) \right\rbrace.
\end{equation}

\noindent This hypersurface is spacelike for black holes growing in mass ($\partial_v M$ > 0), it is timelike for evaporating black holes ($\partial_v M$ < 0), and it is null when $M$ is constant in $v$. The Kodama vector $k^a$, however, is always null along $\mathcal{H}$ in any case, analogously to a timelike Killing vector field in a stationary spacetime. 
More generally, we remark that the equation $r = 2M(v,r)$ may not always possess a solution, in which case the spacetime does not contain a FOTH. However, in this work, we shall exclusively focus on spacetimes that do possess such a horizon. \\

Near the FOTH $\mathcal{H}$, we establish a local geometric structure, following the construction in \cite{KPV:2021ea}. Choosing an arbitrary point $(v_0, r_0 ,\boldsymbol{\Omega}_0) \in \mathcal{H}$, we define the cross section $\mathcal{S}_0$ by \cite{KPV:2021ea}
\begin{equation}
\mathcal{H} \supset \mathcal{S}_0 := \lbrace (v_0 , r_0) \rbrace \times \mathbb{S}^2.
\end{equation}

\begin{figure}[h!]
\centering
\resizebox{0.35\textwidth}{!}{
\begin{tikzpicture}
\coordinate (topleft) at (-4,4);
\coordinate (bottomleft) at (-4,-4);
\coordinate (topright) at (4,4);
\coordinate (bottomright) at (4,-4);
\coordinate (origin) at (0,0);

\coordinate (bhtl) at (-4,0.5);
\coordinate (bhtr) at (-3,0.5);
\coordinate (bhbl) at (-4,-0.5);
\coordinate (bhbr) at (-3,-0.5);
\coordinate (bhc) at (-3.5,0);

\coordinate (th1) at (-3,-4);
\coordinate (th2) at (-1.5,-2);
\coordinate (th3) at (1,1.37);
\coordinate (th4) at (3.3,4);

  \draw[thick, -To] (bottomright) -- (topleft);
  \draw[thick, -To] (bottomleft) -- (topright);

  \draw[ultra thick, purple] (th1) to[out=47,in=-130] node[midway, below, font=\huge]{$\;\;\;\mathcal{H}$} (th2);
  \draw[ultra thick, purple] (th2) to[out=50,in=-127] (origin);
    \draw[ultra thick, purple] (origin) to[out=53,in=-131] (th3);
    \draw[ultra thick, purple] (th3) to[out=49, in=-135] (th4);


\node[right, font=\huge] at (origin) {$\quad \mathcal{S}_0$};
\node[left, font=\huge] at (topleft) {$U$};
\node[right, font=\huge] at (topright) {$V$};
\node[left, font=\huge] at (bottomleft) {$\mathcal{C}_0^\text{out}$};
\node[right, font=\huge] at (bottomright) {$\mathcal{C}_0^\text{in}$};

\draw[black,fill=black] (origin) circle (.5ex);

\end{tikzpicture}
}
\caption{\justifying \small{Sketch of the geometry in the open neighbourhood $\mathcal{U} \subset \mathcal{L}$ (cf. \cite{KPV:2021ea}), including the outer trapping horizon $\mathcal{H}$, the cross section $\mathcal{S}_0 \subset \mathcal{H}$, and the null geodesic congruences $\mathcal{C}_0^\text{in}$ and $\mathcal{C}_0^\text{out}$ emanating from $\mathcal{S}_0$, which are parametrized by the coordinates $(U,V)$, respectively.}}
\label{UVplane}
\end{figure}
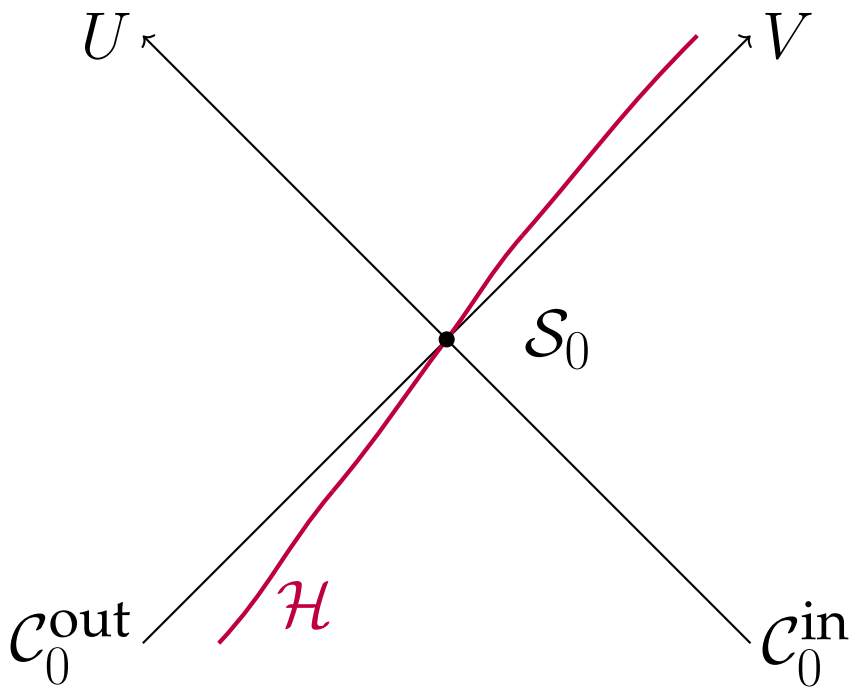

\noindent On an open neighbourhood $\mathcal{U}$ of $(v_0 , r_0) \in \mathcal{L}$, we then introduce local double null coordinates $(U,V)$, given by the metric line element
\begin{equation}
\label{KruskalSzekeresLike}
ds^2 = -2 F(U,V) dU dV + r^2 (U,V) \, \left( d\vartheta^2 + \sin^2(\vartheta) d\varphi^2 \right),
\end{equation}

\noindent such that $U = 0 = V$ on $\mathcal{S}_0$, and the function $F(U,V)$ fulfills $F (0,V) = 1 = F (U,0)$ \cite{KPV:2021ea}. In particular, the coordinates $U$ and $V$ locally parametrize the in- and outgoing null geodesic congruences $\mathcal{C}_0^\text{in}$ and $\mathcal{C}_0^\text{out}$, respectively, see \cite{Poisson:2004tool} and Figure \ref{UVplane}.

\section{QFT in Spherically Symmetric Spacetimes}\label{SecAQFT}
\subsection{Essentials of Algebraic QFT}
First of all, let us briefly summarize some of the most important aspects of the algebraic formulation of QFT, which is based on the general axiomatization of QFT by Haag and Kastler, see \cite{HK:1964aqft}. This theoretical framework describes physical quantum systems in terms of a unital $\ast$-algebra $\mathscr{A}$, where states of the system are given by positive, normalized linear functionals $\omega: \mathscr{A} \to \mathbb{C}$. A connection between the algebraic and the conventional Hilbert (or Fock) space approach is established by the Gelfand-Naimark-Segal (GNS) theorem, see \cite{GN:1943gns,Segal:1947gns}, which ensures that every state $\omega$ on $\mathscr{A}$ gives rise to a Hilbert space $\mathscr{H}_\omega$, a $\ast$-representation $\pi_\omega$ of $\mathscr{A}$ on operators on $\mathscr{H}_\omega$, and a cyclic vector $\Psi_\omega\in\mathscr{H}_\omega$ which satisfies $\omega(O) = \langle \Psi_\omega \vert \pi_\omega(O) \Psi_\omega \rangle$ for all operators $O \in \mathscr{A}$. We refer to \cite{FR:2019aqft,KM:2015aqft} for a more thorough overview of algebraic QFT. \\

Quite generally, the algebra of observables can be constructed by algebraically quantizing a (classical) symplectic space, i.e. a vector space $\Sigma$ equipped with a bilinear, antisymmetric, nondegenerate form $\varsigma$. To every symplectic space $(\Sigma,\varsigma)$, there exists a unique (up to $\ast$-isomorphisms) \emph{Weyl algebra} $\mathscr{W}[\Sigma]$ \cite{BR:1981opalg2}, defined by the Weyl relations for $\xi,\eta\in\Sigma$
\begin{equation}
\label{WeylRelations}
W(0) = \mathbbm{1}_\mathscr{W}, \quad W(\xi)^* = W(-\xi), \quad W(\xi)W(\eta) = e^{-\frac{i}{2} \varsigma(\xi,\eta)} W(\xi + \eta).
\end{equation}

A distinguished class of algebraic states on $\mathscr{W}[\Sigma]$ are the \emph{quasi-free states}
\begin{equation}
\label{QuasiFreeStateDefShort}
\omega_\lambda\big(W(\xi)\big) := e^{-\frac{1}{2} \lambda(\xi,\xi)},
\end{equation}

\noindent which are fully determined by their corresponding two-point function
\begin{equation}
\label{QuasiFree2PF}
\lambda(\xi,\eta) := \mu(\xi,\eta) + \frac{i}{2}\varsigma(\xi,\eta).
\end{equation}

\noindent Here, the (state-dependent) real part $\mu$ of $\lambda$ is purely symmetric, while its imaginary part is, independently of the state, given by the symplectic form $\varsigma$ \cite{KW:1991hadamard}. Moreover, note that $\mu$ only properly defines an algebraic state on $\mathscr{W}[\Sigma]$, if it is positive and fulfills the inequality~\cite{KW:1991hadamard}
\begin{equation}
\label{DominatingInequality}
    \vert \varsigma(\xi,\eta)\vert^2 \leq 4 \, \mu(\xi,\xi) \, \mu(\eta,\eta).
\end{equation}

\noindent Given the nondegeneracy of $\varsigma$, it follows that any such $\mu$ provides a scalar product on the vector space $\Sigma$ \cite{KW:1991hadamard}. \\

In particular, we are interested in quasi-free states which are invariant under a given time evolution, e.g. under the flow generated by a Killing or Kodama vector field. Among those states are thermal equilibrium states, which are characterized in terms of the Kubo-Martin-Schwinger (KMS) condition as follows. Let $\alpha_t$ denote a one-parameter group of time translations acting on the algebra $\mathscr{W}[\Sigma]$. Then, a state $\omega_\beta$ is called a \emph{KMS state} at inverse temperature $\beta$ if it is invariant under the action of $\alpha_t$, and fulfills the relation
\begin{equation}
\label{KMSCondition}
\omega_\beta\big( W(\xi) \, \alpha_{i\beta} W(\eta) \big) = \omega_\beta \big( W(\eta) W(\xi) \big),
\end{equation}

\noindent for all $W(\xi),W(\eta) \in \mathscr{W}[\Sigma]$,  $\xi,\eta\in \Sigma$, see \cite{BR:1981opalg2, KW:1991hadamard, Kubo:1957kms, MS:1959kms, HHW:1967kms} for more details. \\

In the physical setting considered in this work, the symplectic space is given by the space $\mathsf{Sol}$ of solutions to the scalar field equation
\begin{equation}
\label{KleinGordonEquation}
(\nabla^a \nabla_a - m_\phi^2)\phi = 0
\end{equation}

\noindent of mass $m_\phi$ on a globally hyperbolic spacetime $(\mathcal{M},g)$, with compactly supported initial data on any given Cauchy surface $\mathcal{T} \subset \mathcal{M}$. For elements $\phi_1,\phi_2 \in \mathsf{Sol}$, the symplectic form is given by
\begin{equation}
\varsigma(\phi_1,\phi_2) = \int_\mathcal{T} \left( \phi_1 \nabla_a \phi_2 - \phi_2 \nabla_a \phi_1 \right) n^a \, d\mathrm{vol}_\mathcal{T}.
\end{equation}

\noindent Using the causal propagator $E: C_0^\infty(\mathcal{M}) \rightarrow \mathsf{Sol}$, i.e. the advanced-minus-retarded fundamental solution to \eqref{KleinGordonEquation}, see \cite{Verch:1997pur,FR:2019aqft}, one can equivalently define the symplectic form on the quotient space $C_0^\infty(\mathcal{M})/\mathrm{ker}(E)$ of compactly supported test functions by $\sigma(f,h) := \varsigma(Ef,Eh)$, and consequently express the two-point function of a quasi-free state on $\mathscr{W}[\mathsf{Sol}]$ as
\begin{equation}
\Lambda(f,h) := \lambda(Ef,Eh) = \mu(Ef,Eh) + \frac{i}{2}\sigma(f,h).
\end{equation}

Furthermore, a condition for states to be considered physically reasonable is provided by the \emph{Hadamard condition}, which defines a class of quasi-free states whose singularity structure locally reproduces that of the Minkowski vacuum \cite{KW:1991hadamard, Verch:1997pur}. A quasi-free state $\omega_\mu$ on the Weyl algebra $\mathscr{W}[\mathsf{Sol}]$ is called a Hadamard state if its corresponding two-point function $\Lambda(f,h) = \lambda(Ef,Eh)$ restricted to a convex normal neighbourhood $\mathcal{V} \subset \mathcal{M}$ around a Cauchy surface $\mathcal{T}$, i.e. $f,h\in C_0^\infty(\mathcal{V})/\mathrm{ker}(E)$,  takes the form
\begin{equation}
\label{Hadamard2PF}
\Lambda(f,h) = \lim_{\varepsilon \to 0} \int_{\mathcal{V} \times \mathcal{V}} w_H^\varepsilon(x,x') f(x) h(x') \, d\mathrm{vol}_\mathcal{M}(x) d\mathrm{vol}_\mathcal{M}(x'),
\end{equation}

\noindent where the integral kernel $w_H^\varepsilon(x,x')$ possesses the particular singularity structure
\begin{equation}
\label{HadamardSingularityStructure}
w_H^\varepsilon(x,x') = \frac{\mathsf{U}(x,x')}{s_\varepsilon(x,x')} + \mathsf{V}(x,x') \ln\left( s_\varepsilon(x,x')\right) + \mathsf{W}(x,x').
\end{equation}

\noindent Here, $s_\varepsilon$ denotes the ($\varepsilon$-regularized) squared geodesic distance, and the coefficients $\mathsf{U}$ and $\mathsf{V}$ are exclusively determined by the spacetime geometry, see \cite{dWB:1960qftcs, VanVleck:1928det, Morette:1951det}, while $\mathsf{W}$ is a smooth state-dependent contribution \cite{KM:2015aqft}. \\

We conclude this preparatory section with a very brief introduction to Tomita-Takesaki modular theory, which provides a mathematical framework within the algebraic formulation of QFT, see \cite{Takesaki:1970tomita, Borchers:2000modth}. Consider a von Neumann algebra $\mathscr{N}$ of operators on a Hilbert space $\mathscr{H}$, and assume that there is a vector $\Psi \in \mathscr{H}$ that is cyclic and separating for $\mathscr{N}$. The Tomita operator $\mathtt{S}$ is then defined on the dense domain $\mathscr{N} \Psi\subset\mathscr{H}$ via $\mathtt{S}\, O \Psi := O^\ast \Psi$ for all $O \in \mathscr{N}$. Moreover, its polar decomposition $\mathtt{S} = \mathtt{J} \Delta^{1/2}$ yields the modular conjugation $\mathtt{J}$ and the modular operator $\Delta$. In particular, the modular operator $\Delta$ generates a one-parameter group of automorphisms on $\mathscr{N}$ via $\alpha_t(O) := \Delta^{it} O \Delta^{-it}$, known as the \emph{modular flow}, which preserves $\mathscr{N}$ and leaves the state $\omega(O) := \langle \Psi \vert O \Psi \rangle$ invariant \cite{Summers:2006modth}. Furthermore, $\omega$ satisfies the KMS condition at inverse temperature $\beta = 1$ with respect to $\alpha_t$ \cite{Summers:2006modth}, which provides a further mathematical connection between operator algebras and thermal equilibrium states in QFT.

\subsection{Scaling Limit Theory in Spherically Symmetric Spacetimes}\label{SecScaLim}
In this work, we focus on the \emph{scaling limit} of a given Hadamard two-point function towards a null surface, as considered in \cite{KPV:2021ea,MP:2012scalim} (see also \cite{HNS:1984scalim,FH:1987scalim}). In particular, the scaling limit extracts the leading-order short-distance behaviour of the two-point function \cite{MP:2012scalim}, and thus serves as a useful tool for studying the local structure of a state, which can be employed, for instance, to derive the temperature associated to a Killing horizon, see \cite{MP:2012scalim, HNS:1984scalim, FH:1987scalim}. \\

More recently, this framework has been extended to FOTHs in spherically symmetric spacetimes \cite{KPV:2021ea}, the geometric setting presented in the previous section. Concretely, starting with the two-point function $w_H$ of an arbitrary quasi-free Hadamard state $\omega_H$ on a spherically symmetric neighbourhood $\mathcal{U}\times\mathbb{S}^2$ of $\mathcal{S}_0$  ($\mathcal{U}\subset\mathcal{L}$), see Figure \ref{UVplane}, one takes the scaling limit towards $\mathcal{C}_0^{\mathrm{out}}$ \cite{KPV:2021ea}. In this limit, only the leading singularity of $w_H$ survives (see \cite[Appendix]{KPV:2021ea}). Following \cite{KPV:2021ea}, the resulting scaling-limit distribution can be restricted to $\mathcal{C}_0^{\mathrm{in}}$, which yields the universal two-point function
\begin{equation}
\label{ExplicitScalingLimit}
\Lambda (f,h) = - \frac{r_0^2}{\pi} \lim_{\varepsilon \rightarrow 0_+} \int \frac{f (U,0,\boldsymbol{\Omega}) h(U',0,\boldsymbol{\Omega}')}{(U-U'+i\varepsilon)^2} \delta(\boldsymbol\Omega,\boldsymbol\Omega') \, dU dU' d\boldsymbol\Omega^2 d\boldsymbol\Omega'^2.
\end{equation}

\noindent for test functions $f,h \in C^\infty_0(\mathcal{U}\times\mathbb{S}^2)$, where $d\boldsymbol{\Omega}^2 := d\mathrm{vol}_{\mathbb{S}^2} = \sin\vartheta\,d\vartheta\,d\varphi$. Note that this two-point function \eqref{ExplicitScalingLimit} has the same form as the scaling limit of a Hadamard two-point function towards a Killing horizon, see \cite{MP:2012scalim,KW:1991hadamard}. Consequently, the considerations in this work can, in principle, also be applied to other spacetimes that possess a Killing horizon, see also \cite{DMV:2026axdef}. \\

Based on the scaling-limit two-point function \eqref{ExplicitScalingLimit}, one may then construct a near-horizon quantum field theory (placed on $\mathcal{C}_0^\mathrm{in}$) as follows \cite{KPV:2021ea}. Given the symplectic space of test functions $C_0^\infty(\mathcal{C}_0^{\mathrm{in}})$ with symplectic form 
\begin{equation}
\label{ScaLimSymplecticForm}
\sigma(f,h) = 2\text{Im}\bigl(\Lambda(f,h)\bigr) = r_0^2 \int \bigl( (\partial_U f) h - (\partial_U h) f  \bigr) \,dU d\boldsymbol{\Omega}^2
\end{equation}

\noindent for $f,h \in C_0^\infty(\mathcal{C}_0^\mathrm{in})$, there exists a unique associated Weyl algebra $\mathscr{W}[C_0^\infty(\mathcal{C}_0^{\mathrm{in}})]$, henceforth denoted by $\mathscr{W}$. Then, by means of the Hadamard two-point function $\Lambda$, a quasi-free Hadamard state $\omega_\Lambda$ on $\mathscr{W}$ is defined by
\begin{equation}
\label{QuasiFreeLambdaState}
\omega_\Lambda \bigl(W(f)\bigr) := e^{-\frac{1}{2}\Lambda(f,f)}, 
\end{equation}

\noindent for all $W(f) \in \mathscr{W}$, $f \in C_0^\infty(\mathcal{C}_0^\mathrm{in})$. A particularly important physical property of the state $\omega_\Lambda$ is that it is a KMS state with respect to the Kodama flow projected to $\mathcal{C}_0^\mathrm{in}$, which acts as affine dilations along $\mathcal{C}_0^\mathrm{in}$ \cite{KPV:2021ea}, at inverse temperature $\beta = \frac{2\pi}{\kappa_0}$ \cite{KPV:2021ea}, where $\kappa_0$ denotes the Kodama surface gravity, see \cite{KPV:2021ea,Faraoni:2015horizons}, evaluated at $r=r_0$. Hence, the scaling limit theory, described by the state $\omega_\Lambda$ on the algebra $\mathscr{W}$, consistently yields the associated horizon temperature $T_\mathcal{H} = \frac{\kappa_0}{2\pi}$ \cite{KPV:2021ea}, see also \cite{KW:1991hadamard}.

\subsection{Relative Entropy}\label{SecUndeformedRelEnt}
The relative entropy $S^{\mathrm{rel}}(\omega_1 \vert \omega_2)$ between two algebraic states $\omega_1$ and $\omega_2$ on a von Neumann algebra $\mathscr{N}$ is a quantum information theoretical quantity that quantifies the distinguishability of the two states. More precisely, performing $N$ independent measurements, the probability of mistakenly identifying a system in state $\omega_1$ as being in state $\omega_2$ decays asymptotically as $e^{-N S^{\mathrm{rel}}(\omega_1 \vert \omega_2)}$ for large $N$ \cite{HI:2019new}. From a physical perspective, this quantity has numerous important applications. For instance, it can be employed to derive the Bekenstein bound \cite{Casini:2008rebb}, the quantum null energy condition (QNEC) \cite{HL:2025qnec}, and a UV-finite version of the Ryu-Takayanagi relation in the framework of AdS$_3$/CFT$_2$~\cite{DMSV:2026rt}. Furthermore, in various semiclassical scenarios, the relative entropy satisfies an area law~\cite{KPV:2021ea,DFGMMP:2024dS}, which plays an important role in a thermodynamic approach to the semiclassical Einstein equations, see \cite{DM:2025sce}. \\

For an explicit computation of the relative entropy, closely following \cite{KPV:2021ea}, the scaling limit theory constructed above serves as a useful framework. In this subsection, we briefly review this derivation, as these calculations will be essential for the subsequent results of this work. Consider the Araki-Uhlmann formula \cite{Araki:1976relent,Uhlmann:1977relent}
\begin{equation}
\label{ArakiRelativeEntropy}
S^\text{rel}(\omega_1 \vert \omega_2) := - \langle \Psi_2 \, \vert \, \ln(\Delta_{\omega_1 , \omega_2}) \Psi_2 \rangle,
\end{equation}

\noindent for the relative entropy between two states $\omega_1$ and $\omega_2$ on $\mathscr{N}$, where $\Psi_i \in \mathscr{H}$ denote the cyclic and separating vectors corresponding to $\omega_i$ ($i=1,2$), and $\Delta_{\omega_1 , \omega_2}$ denotes the relative modular operator between the two states, see, e.g. \cite{AM:1982rel}. If we restrict ourselves to the case that $\omega_2$ is a coherent excitation of $\omega_1$, i.e. $\Psi_2 = \mathfrak{U} \Psi_1$ for some unitary operator $\mathfrak{U}\in\mathscr{N}$, the relative entropy can be expressed in the simplified form \cite{Longo:2019relent,Hollands:2020relent}
\begin{equation}
\label{LongoRelativeEntropy}
S^\text{rel}(\omega_1 \vert \omega_2) = i\left.\frac{d}{dt}\right\vert_{t=0} \left\langle \Psi_1 \, \left\vert \, \mathfrak{U}^\ast \Delta_{\omega_1}^{it} \mathfrak{U} \, \Psi_1 \right\rangle. \right.
\end{equation}

Returning to the scaling limit theory from Section \ref{SecScaLim}, a coherent excitation of the state $\omega_\Lambda$ with respect to some $W(f)\in\mathscr{W}$ ($f\in C_0^\infty(\mathcal{C}_0^\mathrm{in})$) is defined by
\begin{equation}
\label{CoherentState}
\omega_f \big( W(h) \big) := \omega_\Lambda \big( W(f)^\ast \, W(h) \,W(f) \big), 
\end{equation}

\noindent for all $W(h)\in\mathscr{W}$ ($h\in C_0^\infty(\mathcal{C}_0^\mathrm{in})$). Furthermore, we use the GNS representation $\pi_\Lambda$ for the state $\omega_\Lambda$, to obtain the von Neumann algebra $\mathscr{N}:=\pi_\Lambda(\mathscr{W})''$, i.e. the (weak closure of the) double commutant of the algebra $\pi_\Lambda(\mathscr{W})$, for which the coherent state \eqref{CoherentState} can be written as
\begin{equation}
\label{CoherentStateGNSRep}
\omega_f \big( W(h) \big) = \langle \Psi_f \, \vert \, \pi_\Lambda (W(h)) \,\Psi_f \rangle = \langle \Psi_\Lambda \, \vert \, \pi_\Lambda(W(f))^\ast \,\pi_\Lambda (W(h)) \,\pi_\Lambda(W(f)) \, \Psi_\Lambda \rangle ,
\end{equation}

\noindent where $\Psi_f$ and $\Psi_\Lambda$ denote the cyclic GNS vectors of the states $\omega_f$ and $\omega_\Lambda$, respectively. In particular, the vector $\Psi_\Lambda \in \mathscr{H}_\Lambda$ is not only cyclic, but also separating for $\mathscr{N}$ \cite{KPV:2021ea}. \\

Next, we recall that $\omega_\Lambda$ is a KMS state with respect to the Kodama flow projected to $\mathcal{C}_0^{\mathrm{in}}$, which acts as an affine dilation $\mathtt{D}_t$ on $f\in C_0^\infty(\mathcal{C}_0^{\mathrm{in}})$ \cite{KPV:2021ea}, i.e.
\begin{equation}
\label{Dilation}
(\mathtt{D}_t f)(U,\boldsymbol{\Omega}) = f\!\left(e^{\kappa_0 t}U,\boldsymbol{\Omega}\right).
\end{equation}

\noindent In particular, this means that the corresponding two-point function $\Lambda$ and its antisymmetric part $\sigma$ are invariant under $\mathtt{D}_t$, i.e. $\Lambda(\mathtt{D}_t f,\mathtt{D}_t h)=\Lambda(f,h)$ and $\sigma(\mathtt{D}_t f,\mathtt{D}_t h)=\sigma(f,h)$ for all $t\in\mathbb{R}$ and $f,h\in C_0^\infty(\mathcal{C}_0^{\mathrm{in}})$. Furthermore, there exists an automorphic action $\alpha_t$ of $\mathtt{D}_t$ on $\mathscr{W}$, acting as $\alpha_t\big(W(f)\big) = W(\mathtt{D}_t f)$ \cite{KPV:2021ea}, as well as a corresponding strongly continuous unitary implementation $\mathtt{U}$ on the von Neumann algebra $\mathscr{N}$, which acts as
\begin{equation}
\mathtt{U}_t \pi_\Lambda(W(f)) \Psi_\Lambda = \pi_\Lambda (\alpha_t W(f)) \Psi_\Lambda,
\end{equation}

\noindent and leaves the vector $\Psi_\Lambda$ invariant \cite{KPV:2021ea}, i.e. $\mathtt{U}_t \Psi_\Lambda = \Psi_\Lambda$ for all $t\in\mathbb{R}$. \\

Accordingly, on the right von Neumann algebra $\mathscr{N}_\mathcal{R}$, generated by test functions supported on $\mathcal{C}_0^{\mathrm{in},\mathcal{R}} = \mathbb{R}_-\times\mathcal{S}_0$, we may formulate the KMS property of $\omega_\Lambda$ in terms of the modular flow, see also \cite{Borchers:1992cpt,SV:1996tomitaki}. In our setting, this means that the modular flow on $\mathscr{N}_\mathcal{R}$ is implemented by the unitary action $\mathtt{U}$ of affine dilations, so that the modular operator takes the concrete form
\begin{equation}
\label{RightModularOperator}
\Delta_\mathcal{R}^{it} = \mathtt{U}_{\beta t},
\end{equation}

\noindent with $\beta = \frac{2\pi}{\kappa_0}$, as established in \cite{KPV:2021ea}. \\

Given the explicit form \eqref{RightModularOperator} of the modular operator, we are thus able to compute the relative entropy between $\omega_\Lambda$ and a coherent excitation $\omega_f$. Using formula \eqref{LongoRelativeEntropy}, we obtain
\begin{align}
S^\text{rel}(\omega_\Lambda \vert \omega_f) &=  i \left.\frac{d}{dt}\right\vert_{t=0} \langle \Psi_f \, \vert \, \Delta^{it}_\mathcal{R} \Psi_f \rangle
=: i \left.\frac{d}{dt}\right\vert_{t=0} \omega_\Lambda \left( W(-f) W(f^t) \right),
\label{UndeformedRelativeEntropy}
\end{align}

\noindent where $f^t$ is shorthand notation for $f^t (U, \boldsymbol\Omega) = \left( \mathtt{D}_{\beta t} f \right) (U, \boldsymbol\Omega) = f \left(e^{2\pi t} U , \boldsymbol\Omega \right)$. Evaluating the algebraic state $\omega_\Lambda$ in expression \eqref{UndeformedRelativeEntropy} explicitly, we obtain that
\begin{equation}
\omega_\Lambda \left( W(-f) W(f^t) \right) = e^{\frac{i}{2}\sigma(f,f^t)}e^{-\frac{1}{2}\Lambda(f^t-f,f^t-f)}.
\end{equation}

\noindent Ultimately, using that $\left.\frac{d}{dt}\right\vert_{t=0}\Lambda(f^t-f,f^t-f) = 0$, together with $f^t\vert_{t=0} = f$, the relative entropy between $\omega_\Lambda$ and $\omega_f$ amounts to \cite{KPV:2021ea}
\begin{equation}
\label{UndeformedRelativeEntropyResult}
S^\text{rel}(\omega_\Lambda | \omega_f) = \frac{1}{2}\left. \frac{d}{dt} \right\vert_{t=0} \sigma (f^t,f) = -2\pi r_0^2 \int_{\mathcal{C}_0^{\mathrm{in},\mathcal{R}}} U \left(\partial_U f(U,\boldsymbol\Omega)\right)^2 dU d\boldsymbol\Omega^2,
\end{equation}

\noindent which scales proportionally to the area of the horizon cross section $\mathcal{S}_0$, as originally shown in \cite{KPV:2021ea}, see also \cite{DFGMMP:2024dS}.

\section{Spherical Deformations}\label{SecDeformations}
\subsection{Generalized Rieffel Deformations}
The central goal of this work is to implement a noncommutative description of the horizon cross section $\mathcal{S}_0 \cong \mathbb{S}^2$ into the QFT described above. Hence, the mathematical starting point for our construction is the Rieffel product, see \cite{Rieffel:1993defq}, which provides a framework to deform the algebra of observables of a QFT in order to effectively describe a QFT on a noncommutative spacetime \cite{GL:2007fields,BS:2008wcn,BLS:2011wcrd}. \\

\begin{figure}[h!]
\centering
\begin{tikzcd}[row sep=huge, column sep=huge]
\lbrack X^a , X^b \rbrack_\Theta = -2i\Theta^{ab} \quad \arrow[r]
& \quad \omega (\phi(f) \times_\Theta \phi(g)) \\
\lbrack X^a , X^b \rbrack = 0 \quad\,\,\quad \arrow[r] \arrow[u, "\times_\Theta"]
 & \quad \omega (\phi(f)\phi(g)) \arrow[u, "\times_\Theta"]
\end{tikzcd}
\caption{\justifying \small{Schematic diagram depicting the relation between Rieffel deformations and smeared field operators $\phi(f)\in\mathscr{A}$ on a noncommutative spacetime, evaluated in some state $\omega$ on the algebra $\mathscr{A}$. Applying a Rieffel deformation to the product of Minkowski coordinate operators $X^a$ yields the noncommutative geometry of Moyal-Weyl spacetime, characterized by the commutator $[X^a,X^b]_\Theta = -2i\Theta^{ab}$ with respect to the deformed product $\times_\Theta$. Equivalently, deforming the operator product in the algebra of a QFT on Minkowski spacetime gives rise to the corresponding theory on Moyal-Weyl spacetime \cite{GL:2007fields,BS:2008wcn,BLS:2011wcrd}.}}
\label{DefQFTtoQST}
\end{figure}
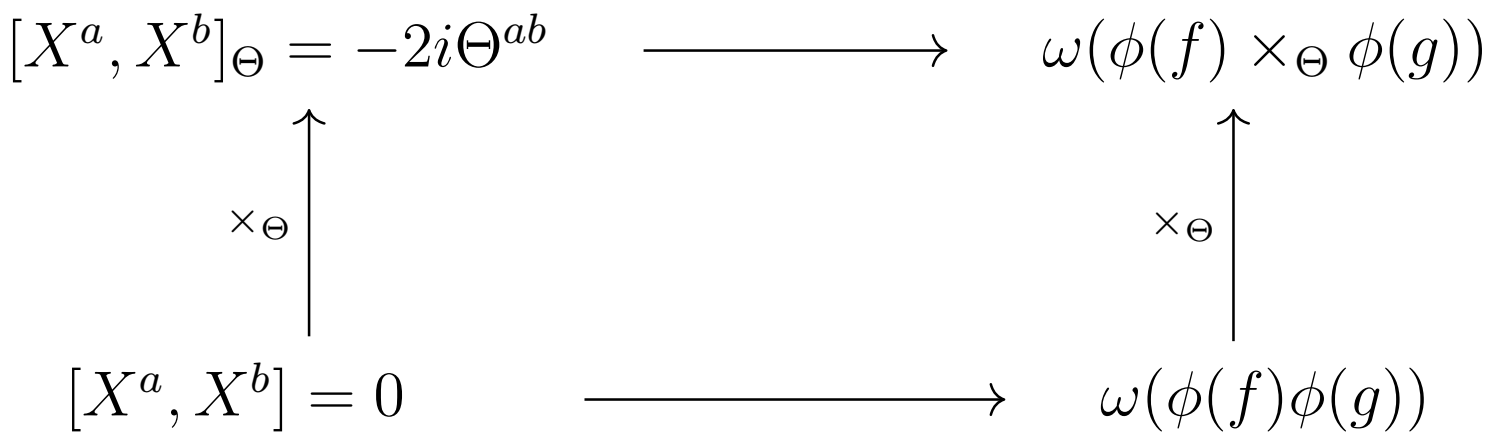

More concretely, one may think of the Rieffel product as a noncommutative product between elements in some algebra $\mathscr{A}$, which is defined in terms of the group action of Minkowski spacetime translations and an antisymmetric matrix $\Theta$. In particular, the Rieffel product is associative, compatible with the $*$-involution of $\mathscr{A}$, and reduces to the pointwise product in the commutative limit $\Theta \to 0$. Moreover, it is equivalent to the Groenewold-Moyal-Weyl star product, see \cite{Groenewold:1946prod,Moyal:1949prod}, which also plays a central role in the formulation of QFT on Moyal-Weyl spacetime \cite{GL:2007fields,FW:2007dqft}. From a physical perspective, deforming the operator algebra of a given QFT  with respect to the Rieffel product corresponds to reformulating a QFT on classical Minkowski spacetime as a QFT on a noncommutative Moyal-Weyl background, see Figure \ref{DefQFTtoQST}, producing interaction terms that are absent in the undeformed free theory. For a more comprehensive overview of the Rieffel product and its use in the study of QFT on noncommutative spacetime, we refer to \cite{Rieffel:1993defq,BS:2008wcn,BLS:2011wcrd}. \\

While the interrelation between Rieffel deformations and the construction of quantum field theories in noncommutative backgrounds is well studied in flat spacetime, a generalization of the Rieffel product, and its application to QFT, to curved spacetimes has only been introduced rather recently in \cite{Much:2021mdga, Much:2025genrd}. More specifically, this generalization requires the existence of a Poisson structure on the spacetime manifold $\mathcal{M}$, see \cite{Vaisman:1994poisson, Waldmann:2007poisson}. In the remainder of this subsection we summarize the most essential mathematical definitions and properties of the generalized Rieffel product\footnote{We refer to \cite{Much:2025genrd,Much:2021mdga} for a much more exhaustive discussion.}, with particular focus on its realization on the $2$-sphere $\mathbb{S}^2$ as a Riemannian submanifold of a spherically symmetric spacetime.

\begin{definition}
Consider a spacetime (sub-) manifold $(\mathcal{M},g)$ with covariant derivative $\nabla$. A Poisson bivector $\Pi^{ab}$ on $(\mathcal{M},g)$ is defined as a smooth antisymmetric ${2\choose 0}$-tensor field that fulfills
\begin{equation}
\Pi^{ab} \nabla_a \Pi^{cd} + \Pi^{ac} \nabla_a \Pi^{db} + \Pi^{ad} \nabla_a \Pi^{bc} = 0.
\end{equation}
\end{definition}

\begin{definition}
Consider a manifold $\mathcal{M}$ and the tangent space $T_x\mathcal{M}$ at some point $x\in\mathcal{M}$. The exponential map $\exp_x:T_x\mathcal{M} \rightarrow \mathcal{M}$ is then defined as the map
\begin{equation}
    \exp_x(v) = \gamma_v(1),
\end{equation}

\noindent where $\gamma_v$ denotes the unique geodesic curve with initial conditions $\gamma_v(0) = x$ and $\dot{\gamma}_v(0)=v$ that is defined on the interval $[0,1]$.
\end{definition}

\begin{definition}
Consider a spacetime (sub-) manifold $(\mathcal{M},g)$ with Poisson bivector $\Pi^{ab}$, so that $\Theta^{ab} := \theta\Pi^{ab}$ with deformation parameter $\theta\in\mathbb{R}$, and a cutoff function $\psi\in C^\infty_0 (T\mathcal{M}\times T\mathcal{M})$ with $\psi(0,0)=1$. Then, the generalized Rieffel product $\star_\Theta$ between two test functions $f,h\in C^\infty_0(\mathcal{M})$ at a point $x\in\mathcal{M}$ is (formally) defined by
\begin{align}
\left(f \star_\Theta h\right)(x) &:=  \lim_{\varepsilon\rightarrow 0} \iint_{\mathcal{E}\times\mathcal{E}} \psi(\varepsilon u, \varepsilon v) \,e^{-i g(u,v)} f\left( \exp_x(\Theta u) \right)\, h\left( \exp_x(v) \right)\, d^n u \, d^n v,
\label{MuchProduct}
\end{align}

\noindent where $g(u,v) = g_{ab}u^a v^b$, $\Theta u$ is coordinate-free notation for $(\Theta u)^a = \Theta^a_{\;b} u^b$, and $\mathcal{E}\subseteq T_x\mathcal{M}$ denotes the domain over which the exponential map $\mathrm{exp}_x$ is well-defined.
\end{definition}

\noindent \textbf{Remark.} If $(\mathcal{M},g)$ is geodesically complete, then it holds by definition that $\mathcal{E} = T_x\mathcal{M}$ \cite{Lee:2012mfld}. In particular, this includes any compact Riemannian (sub-) manifold \cite{Lee:2012mfld}, such as $\mathbb{S}^2$, which is our main case of interest. Thus, we henceforth assume that the manifold subject to the deformation is geodesically complete, in order to avoid technical issues concerning the domain of the exponential map. \\

It is shown in \cite{Much:2021mdga,Much:2025genrd} that the oscillatory integral \eqref{MuchProduct} defining the generalized Rieffel product $\star_\Theta$ is well defined for $f,h \in C^\infty_0(\mathcal{M})$ and fulfills several of the standard properties of a star product, see also \cite{Kontsevich:2003defq,Waldmann:2007poisson}. More precisely, $\star_\Theta$ is unital\footnote{Note that if $\mathcal{M}$ is noncompact, the constant function $1$ is not compactly supported. Nonetheless, $f \star_\Theta 1$ remains well-defined, as explained in, e.g. \cite{DMV:2026axdef}.} ($f \star_\Theta 1 = 1 \star_\Theta f = f$) and has the correct commutative limit $\lim_{\theta \to 0} f \star_\Theta h = f\,h$ for all $f,h \in C^\infty_0(\mathcal{M})$ \cite{Much:2021mdga,Much:2025genrd}. Moreover, in the trivial case $(\mathcal{M},g) = (\mathbb{R}^4,\eta)$, $\star_\Theta$ reduces to the standard Rieffel product, see \cite{Rieffel:1993defq,Much:2021mdga,Much:2025genrd}. However, strict associativity of $\star_\Theta$ is generally not guaranteed. Nonetheless, this problem may be overcome by working perturbatively and expanding $\star_\Theta$ up to second order in the deformation parameter $\theta$, which is consistent with the physical picture that $\theta$ is of the order of the Planck length $\ell_P$, and hence relatively small. Under the additional condition that the Poisson tensor fulfills $\Theta^{ab}\nabla_a \Theta^{cd}=0$, one perturbatively obtains the following associative expression \cite{Much:2025genrd}.

\begin{lemma}
\label{FirstOrderCorollaryZ}
If $\Theta^{ab}$ fulfills the associativity condition $\Theta^{ab}\nabla_a\Theta^{cd}=0$, then, the expansion up to second order in the deformation parameter $\theta$ of the generalized Rieffel product is associative and takes the concrete form
\begin{equation}
\label{FirstOrderMuchProduct}
(f \star_\Theta h)(x) = f(x) h(x) - i\Theta^{ab} \partial_a f(x) \partial_b h(x) - \frac{1}{2} \Theta^{ab} \Theta^{cd} \nabla_a \partial_c f(x) \nabla_b \partial_d h(x) + \mathcal{O}(\theta^3).
\end{equation}
\end{lemma}

\noindent The proof of this statement is given in \cite{Much:2025genrd}. \\

\noindent \textbf{Remark.} When restricting to $v\in T_x\mathcal{M}$ within the injectivity radius $\mathrm{inj}(\mathcal{M})$, see \cite{Lee:2012mfld}, the set of transformations generated by the exponential map forms a group \cite{Mueck:2001group}, mirroring the group action of spacetime translations that underlies the standard Rieffel product. Clearly, this analogy breaks down beyond $\mathrm{inj}(\mathcal{M})$, where $\exp_x$ ceases to be a diffeomorphism\footnote{For our case of interest, i.e. $\mathcal{M} = \mathbb{S}^2$, we have $\mathrm{inj}(\mathbb{S}^2)=\pi$, so that $\mathrm{exp}_x$ fails to be uniquely invertible for $v \in T_x\mathbb{S}^2 \cong \mathbb{R}^2$ with $\Vert v \Vert \geq \pi$.}. However, we emphasize that the construction and properties of $\star_\Theta$ established above do \emph{not} rely on such a local group property. In particular, restricting the integration domain to the open ball $B_{\mathrm{inj}(\mathcal{M})}(0)\subset T_x\mathcal{M}$ would introduce additional technical complications, rather than resolve them. \\

The noncommutative geometry resulting from the generalized Rieffel product is then, in analogy to the flat case, expressed in terms of a deformed commutator, as already indicated in Figure \ref{DefQFTtoQST}, which leads us to the following definition and result from \cite{Much:2021mdga,Much:2025genrd}.

\begin{definition}\label{DefDeformedCommutator}
The deformed commutator $[\cdot , \cdot]_\Theta$ with respect to the generalized Rieffel product $\star_\Theta$ is for $f,h\in C_0^\infty(\mathcal{M})$ defined by
\begin{equation}
\left[f , h\right]_\Theta (x) := (f \star_\Theta h)(x) - (h \star_\Theta f)(x).
\end{equation}
\end{definition}

\begin{lemma}\label{LemmaDeformedGeometry}
Let $(\mathcal{M},g)$ be a spacetime manifold with Poisson bivector $\Pi^{ab}$, such that $\Theta^{ab}=\theta \Pi^{ab}$ fulfills the associativity condition $\Theta^{ab}\nabla_a\Theta^{cd}=0$ for arbitrary deformation parameters $\theta\in\mathbb{R}$. Then, the noncommutative structure between spacetime coordinates in $\mathcal{M}$ with respect to $\Theta^{ab}$ is given to all orders in $\theta$ by
\begin{equation}
\label{DeformedGeometryCommutator}
\left[ x^a , x^b \right]_\Theta = - 2i \Theta^{ab}(x).
\end{equation}
\end{lemma}

\noindent This statement follows directly from the expansion in Lemma \ref{FirstOrderCorollaryZ}, using that all higher-order contributions in $\theta$ vanish, as outlined in \cite{Much:2025genrd}. Note that in the trivial example of Minkowski spacetime, which has a unique constant Poisson bivector, Lemma \ref{LemmaDeformedGeometry} consistently recovers the noncommutative structure of Moyal-Weyl spacetime, see \cite{Much:2025genrd}.

\subsection{Geometry of the Noncommutative $2$-Sphere}\label{SecGeomS2}
In this work, we are specifically interested in the noncommutative structure of $\mathbb{S}^2$, induced by the generalized Rieffel product. Parametrizing $\mathbb{S}^2$ in terms of angular coordinates $\boldsymbol{\Omega}=(\vartheta,\varphi)\in(0,\pi)\times(0,2\pi)$, the corresponding Poisson bivector, which also satisfies the associativity condition $\Pi^{ab}\nabla_a\Pi^{cd}=0$, is (up to an overall constant) given by \cite{Much:2025genrd}
\begin{equation}
\label{PoissonAngularCoordinates}
\bigl(\Pi^{ab}\bigr)= \frac{1}{\rho}
\begin{pmatrix}
0 & \csc\vartheta \\
-\csc\vartheta & 0
\end{pmatrix}.
\end{equation}

\noindent where $\rho$ denotes the radius of the sphere. Note that the deformation parameter $\theta$ is of the order of the Planck length $\ell_P$ , so that $\Theta^{ab} := \theta\Pi^{ab}$ on $\mathbb{S}^2$ is overall dimensionless. \\

Equivalently, one may consider the standard embedding $\iota_\rho:\mathbb{S}^2\to\mathbb{R}^3$, see, e.g. \cite{Lee:2012mfld}, whose image consists of all points at Euclidean distance $\rho$ from the origin in some coordinate system $(X^1,X^2,X^3)$, i.e.
\begin{equation}
\iota_\rho(\mathbb{S}^2)=\Bigl\{x\in\mathbb{R}^3 \ \Big|\ \|X(x)\|=\sqrt{X^1(x)^2+X^2(x)^2+X^3(x)^2}=\rho\Bigr\},
\end{equation}

\noindent leading to the coordinate transformation relations
\begin{align}
X^1(x)&=\rho\,\sin\big(\vartheta(x)\big)\cos\big(\varphi(x)\big), \label{S2EmbeddingX}\\
X^2(x)&=\rho\,\sin\big(\vartheta(x)\big)\sin\big(\varphi(x)\big), \label{S2EmbeddingY}\\
X^3(x)&=\rho\,\cos\big(\vartheta(x)\big). \label{S2EmbeddingZ}
\end{align}

\noindent A direct computation yields that, in the embedding coordinates $(X^1,X^2,X^3)$, the Poisson tensor takes the form \cite{Much:2025genrd}
\begin{equation}
\label{PoissonEmbeddingCoordinates}
\Pi^{AB}=\epsilon^{ABC}X_C.
\end{equation}

\noindent More precisely, this expression follows from the pull-back of $\Pi$ from $\mathbb{R}^3$ to $\mathbb{S}^2$, which in terms of the Jacobi matrix $M^a_{\;A}=\tfrac{\partial\Omega^a}{\partial X^A}$ reads as
\begin{equation} 
\Pi^{ab}=M^a_{\;A}\,\Pi^{AB}\,(M^\top)_B^{\;\;b}.
\end{equation}

Consequently, according to Lemma \ref{LemmaDeformedGeometry}, the generalized Rieffel deformation induces the commutation relations
\begin{equation}
\label{FuzzySphereCommutator}
[X^A,X^B]_\Theta=-2i\theta\,\Pi^{AB}=-2i\theta\,\epsilon^{ABC}X_C,
\end{equation}

\noindent i.e. an $\mathfrak{su}(2)$-type algebra for the embedding coordinates $(X^1,X^2,X^3)$, for which the structure constants are determined by the Poisson structure. This is the well-known \emph{fuzzy sphere}, originally introduced by Madore \cite{Madore:1992fs}, see also \cite{GP:1993ncm,GKP:1996ncqft}. This result aligns with earlier works that recover the fuzzy sphere through a Hopf fibration and subsequent projection of Moyal-Weyl spacetime obtained by the usual star-product deformation, see \cite{HLSJ:2002fuzz}. \\

An explicit construction of the fuzzy sphere $\mathbb{FS}^2$ in the sense of Madore \cite{Madore:1992fs} is realized in terms of irreducible representations of the Lie algebra $\mathfrak{su}(2)$ on the space $\mathscr{M}_n$ of complex $n\times n$ matrices, for some finite $\mathbb{N}\ni n \geq 2$. More precisely, we recall that the geometry of the classical sphere $\mathbb{S}^2$ corresponds to the commutative algebra $\mathscr{C}(\mathbb{S}^2)\subset L^2(\mathbb{S}^2,d\boldsymbol{\Omega}^2)$ of functions that can be expanded in terms of Laplacian spherical harmonics $Y_{lm}$ as \cite{Madore:1992fs}
\begin{equation}
\label{SphereExpansion}
f(X^1,X^2,X^3)=\sum_{k=0}^\infty f_{A_0\cdots A_k}\, X^{A_0} \cdots X^{A_k} = \sum_{l=0}^\infty \sum_{m=-l}^l c_{lm} Y_{lm}(\boldsymbol{\Omega}).
\end{equation}

\noindent The construction of the fuzzy sphere then consists of noncommutative approximations of $\mathscr{C}(\mathbb{S}^2)$ in terms of irreducible representations $J$ of $\mathfrak{su}(2)$ on $\mathscr{M}_n$ in the following way. Each $X^A$ is associated with some $J^A\in\mathscr{M}_n$ of $\mathfrak{su}(2)$, i.e. complex $n\times n$ matrices that fulfill the commutation relation \cite{Madore:1992fs}
\begin{equation}
\label{su2commutator}
[J^A,J^B] = -2i \frac{\rho}{\sqrt{n^2-1}} \epsilon^{ABC} J_C.
\end{equation}

\noindent Note that in this construction, the noncommutativity scale $\theta$ is proportional to $\tfrac{\rho}{n}$ for sufficiently large $n$. Physically, this means that, for increasing $n$, more points on $\mathbb{FS}^2$ can be distinguished, whereas smaller values of $n$ correspond to lower resolution and stronger noncommutativity of $\mathbb{FS}^2$, see \cite{Madore:1992fs}. \\

Alternatively, each spherical harmonic function $Y_{lm}$ can be associated with a matrix $T_{lm}\in\mathscr{M}_n$, called a fuzzy harmonic, see, e.g. \cite{TS:2021fuzz}. Consequently, each function $f\in \mathscr{C}(\mathbb{S}^2)$ possesses a noncommutative approximation $F\in\mathscr{M}_n$, given by
\begin{equation}
\label{FuzzyMatrixExpansion}
F = \sum_{k=0}^{n-1} F_{A_0 \cdots A_k} \, J^{A_0} \cdots J^{A_k} = \sum_{l=0}^{n-1} \sum_{m=-l}^l C_{lm}\, T_{lm}.
\end{equation}

The fuzzy sphere has already been explored in previous works as an effective model for quantum aspects of black holes, including proposals to model the event horizon as a fuzzy sphere \cite{Dolan:2005qbh}, to study the holographic properties of the horizon geometry \cite{SheikhJabbari:2006fuzz}, and to use its nontrivial topology as a potential resolution of the information loss paradox~\cite{Silva:2008fsbh}. Motivated by these ideas, we now proceed to effectively implement a noncommutative spherical geometry exhibiting the features of the fuzzy sphere into the spherically symmetric background spacetime of a QFT by means of a generalized Rieffel deformation.

\subsection{Spherically Deformed QFT}\label{SecSphericalDeformation}
In order to implement a noncommutative geometry into the background of a QFT, we generally need to make the generalized Rieffel product $\star_\Theta$ applicable to two-point correlation functions. Therefore, we require a bilocal extension\footnote{We refer to \cite{FW:2007dqft} for a related discussion within a flat background spacetime.} of $\star_\Theta$ to two distinct nearby points $x,x'\in\mathcal{V}$ within a convex normal neighbourhood $\mathcal{V}\subset\mathcal{M}$, see \cite{Much:2021mdga} for details. More specifically, this extension is constructed by geodesically transporting one argument in the integrand of \eqref{MuchProduct} from $x$ to $x'$ along the unique geodesic contained in $\mathcal{V}$, which ensures that the transport is well-defined.

\begin{definition}\label{DefTwoPointMuchProduct}
Let $(\mathcal{M},g)$ be a spacetime (sub-) manifold with Poisson bivector $\Pi^{ab}$ and define $\Theta^{ab} := \theta \Pi^{ab}$, as before. Given two test functions $f,h\in C_0^\infty(\mathcal{M})$ and a cutoff function \linebreak $\psi\in C^\infty_0 (T\mathcal{V}\times T\mathcal{V})$ such that $\psi(0,0)=1$, we define the generalized Rieffel product $\star_\Theta$ for two different points $x,x'$ in a convex normal neighbourhood $\mathcal{V}\subset\mathcal{M}$ by
\begin{equation}
\label{TwoPointMuchProduct}
f(x) \star_\Theta h(x') = \lim_{\varepsilon\rightarrow 0} \iint \psi(\varepsilon u, \varepsilon v) \,e^{-i g_x(u,v)} f\big( \exp_x\left( \Theta(x) u\right) \big) h\big( \exp_{x'}(G(x',x)v) \big) d^n u \, d^n v,
\end{equation}

\noindent where $g_x(u,v) = g_{ab}(x)u^a v^b$, $G(x',x)$ denotes the geodesic transport from $T_{x}\mathcal{M}$ to $T_{x'}\mathcal{M}$\footnote{$G$ is also often referred to as the parallel propagator, see, e.g. \cite{PPV:2011geod}.}, and the integral is taken over vectors $u,v\in T_x\mathcal{M}$.
\end{definition}

\begin{lemma}\label{LemmaFirstOrderTwoPointProduct}
The expansion of the bilocal generalized Rieffel product \eqref{TwoPointMuchProduct} up to second order in the deformation parameter $\theta$ explicitly takes the form
\begin{equation}
\begin{aligned}
f(x) \star_\Theta h(x') &= f(x)h(x') - i\Theta^{ab}(x) G_b^{\;b'}(x,x') \partial_a f(x) \partial_{b'} h(x') \nonumber \\
&\hspace{0,5cm} - \frac{1}{2} \Theta^{ab}(x) \Theta^{cd}(x) G_b^{\;b'}(x,x') G_d^{\;d'}(x,x') \nabla_a \partial_c f(x) \nabla_{b'}\partial_{d'}h(x')  + \mathcal{O}(\theta^3),
\label{FirstOrderTwoPointMuchProduct}
\end{aligned}
\end{equation}
\end{lemma}

\noindent This follows immediately from combining \cite[Proposition 3.16]{Much:2021mdga} with \cite[Appendix A.1]{Much:2025genrd}.\\

With the theoretical ingredients in place, we are now able to construct the effective implementation of a noncommutative spherical geometry into the background spacetime of a QFT. More precisely, we propose a deformation scheme for scalar QFT in the algebraic formulation, called \emph{spherical deformation}, which is exclusively defined with respect to the spheres of symmetry of a spherically symmetric spacetime. This framework provides a distinct, complementary approach to the quantization of black hole horizon geometry in spherically symmetric spacetimes, as previously pursued in, e.g. \cite{MP:2010qh,ABCK:1998qgbh,Nicolini:2009qbh}.

\newpage
In mathematical terms, let us denote by $\mathscr{A}$ the algebra of observables of a QFT on a spherically symmetric spacetime $(\mathcal{M},g)$ with FOTH, as discussed before. The \emph{spherical deformation} is then defined as a generalized Rieffel deformation of $\mathscr{A}$ with respect to the spheres of symmetry of the background spacetime manifold. This procedure yields a deformed algebra $\mathscr{A}_\Theta$, whose algebraic states are then defined in the following way \linebreak (cf.~\cite{Much:2021mdga,BW:2007lncs,FM:2020defds}).

\begin{definition} \label{DefDefState}
Let $\mathscr{A}$ be a $\ast$-algebra generated by smeared field operators $\phi(f)$. Given a state $\omega$ on $\mathscr{A}$, we define the corresponding deformed state $\omega_\Theta$ by
\begin{equation}
\label{DeformedState}
\omega_\Theta \big(\phi(f)\phi(h)\big) := \omega\big(\phi(f) \star_\Theta \phi(h)\big).
\end{equation}
\end{definition}

\noindent \textbf{Remark.} By definition, the state $\omega$ maps positive elements of $\mathscr{A}$ to nonnegative values. However, deformed products of field operators $\phi \star_\Theta \phi$ need not be strictly positive elements, so that $\omega_\Theta$ may not satisfy the requirement of positivity. Nonetheless, when viewing $\omega_\Theta$ as a formal power series in the deformation parameter $\theta$, positivity of $\omega_\Theta$ holds in the sense of Bahns and Waldmann, see \cite{BW:2007lncs}. More precisely, a formal power series $\sum_{k=0}^\infty p_k\,\theta^k$ is called positive if its lowest-order nonvanishing coefficient $p_0$ is positive \cite{BW:2007lncs}. In the case of $\omega_\Theta$, the zeroth-order coefficient always coincides with the original state $\omega$, which is positive by definition. Nevertheless, throughout most of this work, we impose the stronger requirement that the second-order truncation of the deformed state $\omega_\Theta$ in $\theta$ be positive in the ordinary, nonformal sense. \\

Using the GNS representation of $\omega$ and Definition \ref{DefTwoPointMuchProduct}, equation \eqref{DeformedState} yields the corresponding two-point function $w_\Theta$, which can be written as \cite{Much:2021mdga,FM:2020defds}
\begin{align} 
w_\Theta (f,h) &= \omega_\Theta \left(\phi(f)\phi(h)\right) =\omega\left(\phi(f) \star_\Theta \phi(h)\right) \nonumber = \left\langle \Psi_\omega \left\vert \, \pi_\omega\left(\phi(f)\right) \star_\Theta \pi_\omega\left(\phi(h)\right) \right. \Psi_\omega \right\rangle \nonumber \\ &= \iint \left(f(x) \star_\Theta h(x')\right) \left\langle \Psi_\omega \left\vert \, \pi_\omega\left(\phi(x)\right) \pi_\omega\left(\phi(x')\right) \right. \Psi_\omega \right\rangle d\text{vol}_\mathcal{M}(x) \, d\text{vol}_\mathcal{M}(x'),
\end{align}

\noindent i.e. in terms of $\star_\Theta$ acting on the test functions $f,h\in C_0^\infty(\mathcal{M})$. Furthermore, it is shown in \cite{Much:2021mdga} that $w_\Theta(f,h)$ is indeed well-defined for $f,h \in C^\infty_0(\mathcal{M})$, and that the Hadamard property is preserved under the generalized Rieffel deformation, i.e. if $w$ is of Hadamard form, then $w_\Theta$ is also of Hadamard form, up to second order in $\theta$ \cite{Much:2021mdga}. \\

Following Lemma \ref{LemmaFirstOrderTwoPointProduct}, we may expand the product $\star_\Theta$ up to second order in the deformation parameter $\theta$, in order to obtain the perturbative formula
\begin{align}
w_\Theta (f,h) &= \iint \big(f(x) \star_\Theta h(x')\big) \, w(x,x') \, d\text{vol}_\mathcal{M}(x) \, d\text{vol}_\mathcal{M}(x') \nonumber \\
&= \iint \left(f(x)h(x') - i\overline{\Theta}^{ab'} \partial_a f(x) \partial_{b'} h(x') - \frac{1}{2}\tilde{\Theta}^{ab'cd'} \nabla_a\partial_c f(x) \nabla_{b'} \partial_{d'} h(x')\right) w(x,x') \nonumber \\
&\hspace{1.67cm}d\text{vol}_\mathcal{M}(x) \, d\text{vol}_\mathcal{M}(x') + \mathcal{O}(\theta^3),
\end{align}

\noindent for the deformed two-point function $w_\Theta$, where we have defined the shorthand notations $\overline{\Theta}^{ab'}(x,x'):=\Theta^{ab}(x) G_b^{\;b'}(x,x')$ and $\tilde{\Theta}^{ab'cd'}(x,x'):=\Theta^{ab}(x)\Theta^{cd}(x)G_b^{\;b'}(x,x')G_d^{\;d'}(x,x')$. \\

In this work, we are particularly interested in a spherical deformation of the scaling limit theory presented in Section \ref{SecScaLim} and the subsequent computation of the relative entropy in the deformed theory near the FOTH of the spherically symmetric spacetime. More precisely, we perform a partial generalized Rieffel deformation of the two-point function \eqref{ExplicitScalingLimit} with respect to $\mathbb{S}^2$ while leaving the $U$-dependent contributions undeformed.

\begin{theorem}\label{ThmDeformedScalingLimit}
Let $(\mathcal{M},g)$ be a spherically symmetric spacetime with FOTH and consider the scaling limit two-point function (cf. Section \ref{SecScaLim})
\begin{equation}
\Lambda (f,h) = - \frac{r_0^2}{\pi} \lim_{\varepsilon \rightarrow 0_+} \int \frac{f (U,0,\boldsymbol{\Omega}) h(U',0,\boldsymbol{\Omega}')}{(U-U'+i\varepsilon)^2} \delta(\boldsymbol\Omega,\boldsymbol\Omega') \, dU dU' d\boldsymbol\Omega^2 d\boldsymbol\Omega'^2.
\end{equation}

\noindent towards $\mathcal{C}_0^\mathrm{out}$ (placed on $\mathcal{C}_0^\mathrm{in}$). Then, the corresponding spherically deformed two-point function $\Lambda_\Theta$, i.e. a partial generalized Rieffel deformation of $\Lambda$ with respect to $\mathbb{S}^2$, is up to second order in the deformation parameter $\theta$ given by
\begin{equation}
\label{SecondOrderDeformed2PF}
\Lambda_\Theta (f,h) = \Lambda(f,h) + \frac{\theta^2}{2\rho^2} \Lambda(f,\Delta_{\mathbb{S}^2}h) + \mathcal{O}(\theta^3),
\end{equation}

\noindent where $\Delta_{\mathbb{S}^2}$ denotes the Laplace-Beltrami operator on $\mathbb{S}^2$.
\end{theorem}

\noindent The proof of this theorem is given in Appendix \ref{ProofSphDef}. \\

Next, in order to construct the corresponding Weyl algebra $\mathscr{W}_\Theta$ describing the deformed theory based on $\Lambda_\Theta$, we need to consider a suitable deformed symplectic form. In analogy to \cite{DMV:2026axdef}, we therefore define the expression
\begin{equation}
\label{DeformedSymplecticFormDefinition}
\sigma_\Theta (f,h) := r_0^2 \int_{\mathcal{C}_0^\mathrm{in}} \big( (\partial_U f) \star_\Theta h - (\partial_U h) \star_\Theta f \big)\, dU d\boldsymbol{\Omega}^2.
\end{equation}

\noindent for $f,h \in C_0^\infty(\mathcal{C}_0^\mathrm{in})$.

\begin{theorem}\label{DefSympForm}
Up to second order in the deformation parameter $\theta$, $\sigma_\Theta$ is given by
\begin{equation}
\label{SecondOrderDeformedSymplecticForm}
    \sigma_\Theta(f,h) = \sigma(f,h) + \tfrac{\theta^2}{2\rho^2} \, \sigma(f, \Delta_{\mathbb{S}^2} h) + \mathcal{O}(\theta^3) = 2\mathrm{Im} \left( \Lambda_\Theta(f,h) \right) + \mathcal{O}(\theta^3).
\end{equation}

\noindent Moreover, $\sigma_\Theta$ properly defines a symplectic form for all $f,h \in C_0^\infty(\mathbb{R}\times\mathcal{S}_0)/\mathrm{ker}(\sigma_\Theta)$ (cf. \cite{DMV:2026axdef}), i.e. it is antisymmetric, bilinear, and nondegenerate.
\end{theorem}

\noindent The proof of this statement is given in Appendix \ref{ProofDefSympForm}. \\

Given these explicit second-order results in the deformation parameter $\theta$, we will henceforth focus exclusively on the quadratic approximation of the spherically deformed theory. In other words, we discard all contributions of order $\mathcal{O}(\theta^3)$ and higher, and construct a deformed theory based on the second-order expressions \eqref{SecondOrderDeformed2PF} and \eqref{SecondOrderDeformedSymplecticForm} for the deformed two-point function $\Lambda_\Theta$, and the corresponding deformed symplectic form $\sigma_\Theta$, respectively. \\

First of all, we observe that the deformed two-point function $\Lambda_\Theta$ no longer necessarily has a positive symmetric part $\Lambda_\Theta(f,f)$ for arbitrary $\theta\in\mathbb{R}$ and $f\in C_0^\infty(\mathcal{C}_0^\mathrm{in})$. This follows from the fact that $\Delta_{\mathbb{S}^2}$ is a nonpositive operator on $L^2(\mathbb{S}^2,d\boldsymbol{\Omega}^2)$. We therefore require an upper bound on $\theta$, in order to ensure that $\Lambda_\Theta$ properly defines a quantum state, which we establish as follows. \\

Recall that all test functions $f\in C_0^\infty(\mathcal{C}_0^\mathrm{in})$ can be expanded in terms of angular momentum modes, i.e.
\begin{equation}
f (U, \boldsymbol{\Omega}) = \sum_{l=0}^\infty \sum_{m=-l}^l f_{lm}(U) \, Y_{lm}(\boldsymbol{\Omega}),
\end{equation}

\noindent where $f_{lm}\in C_0^\infty(\mathbb{R})$, and $Y_{lm}\in C^\infty(\mathbb{S}^2)$ denote real-valued orthonormal spherical harmonics (cf. \cite{CD:1953mp}), which are eigenfunctions of the Laplace-Beltrami operator $\Delta_{\mathbb{S}^2}$ on $\mathbb{S}^2$ with eigenvalues $-l(l+1)$ \cite{CD:1953mp}. Accordingly, we may expand the deformed two-point function $\Lambda_\Theta$ in the following way.

\begin{lemma}\label{LemmaExpandedLambdaTheta}
Expanded in terms of angular momentum sectors $l\in\mathbb{N}_0$, the second-order deformed two-point function \eqref{SecondOrderDeformed2PF} takes the form
\begin{equation}
\label{ExpandedLambdaThetaResult}
\Lambda_\Theta (f,h) = \sum_{l=0}^\infty \sum_{m=-l}^l P_l(\theta)\; \chi_\Lambda (f_{lm},h_{lm}),
\end{equation}

\noindent where
\begin{equation}
P_l(\theta) := 1 - \frac{\theta^2}{2\rho^2} \,l (l+1),
\end{equation}

\noindent and $\chi_\Lambda$ denotes the $U$-dependent part of $\Lambda$, i.e.
\begin{equation}
\chi_\Lambda(\mathfrak{f},\mathfrak{h}) := - \frac{r_0^2}{\pi} \lim_{\varepsilon \rightarrow 0_+} \int \frac{\mathfrak{f} (U)  \; \mathfrak{h}(U')}{(U-U'+i\varepsilon)^2} \, dU \,dU',
\end{equation}

\noindent for $\mathfrak{f,h}\in C_0^\infty(\mathbb{R})$.
\end{lemma}

\noindent The proof of this statement is given in Appendix \ref{ProofExpandedLambdaTheta}. \\

From the expansion \eqref{ExpandedLambdaThetaResult} it becomes particularly clear that, for any nonvanishing deformation parameter $\theta$, $\Lambda_\Theta(f,f)$ cannot remain positive in all angular momentum sectors $l\in\mathbb{N}_0$, since $\chi_\Lambda(\mathfrak{f},\mathfrak{f})\geq 0$ for all $\mathfrak{f}\in C_0^\infty(\mathbb{R})$, whereas $P_l(\theta)\leq 0$ whenever
\begin{equation}
    \vert \theta \vert \geq \frac{\sqrt{2}\,\rho}{\sqrt{l(l+1)}}.
\end{equation}

\noindent Consequently, for any nonzero choice of $\theta\in\mathbb{R}$, we require an angular momentum cutoff $L(\theta)\geq 1$, such that
\begin{equation}
\label{UpperBoundTheta}
    \vert \theta \vert < \frac{\sqrt{2}\,\rho}{\sqrt{L(L+1)}} \quad \Leftrightarrow \quad P_L(\theta)>0,
\end{equation}

\noindent which guarantees that $P_l(\theta)>0$ for all retained angular momentum sectors $l\leq L(\theta)$. Accordingly, we restrict the (real-valued) test functions $f,h\in C_0^\infty(\mathcal{C}_0^\mathrm{in})$ to the corresponding finite-mode expansions, i.e. to the function space
\begin{equation}
    \mathscr{C}_{L(\theta)} := \left\lbrace f(U,\boldsymbol{\Omega}) = \sum_{l=0}^L \left. \sum_{m=-l}^l f_{lm}(U)\,Y_{lm}(\boldsymbol{\Omega}) \;\right\vert\; P_L(\theta)>0 \quad \text{and} \quad f_{lm}\in C_0^\infty(\mathbb{R}) \right\rbrace.
\end{equation}

In other words, for any fixed $\theta\neq 0$, the second-order spherically deformed theory is confined to finitely many angular momentum sectors $l\leq L$. Consequently, observables described by $f\in\mathscr{C}_{L(\theta)}$ necessarily exhibit a limited angular localization, since they only contain finitely many angular momentum modes. This truncation strongly resembles the fuzzy sphere $\mathbb{FS}^2$ (cf. Section \ref{SecGeomS2}), which is constructed in terms of noncommutative approximations to smooth functions on $\mathbb{S}^2$ within the angular momentum sectors $l\leq n-1$. In particular, upon the identification $L=n-1$, the upper bound \eqref{UpperBoundTheta} for the deformation parameter $\theta$ is compatible with the noncommutativity scale
\begin{equation}
\label{MadoreFulfillsBound}
    \theta = \frac{\rho}{\sqrt{n^2-1}} < \frac{\sqrt{2}\rho}{\sqrt{L(L+1)}}
\end{equation}

\noindent of Madore's original construction \cite{Madore:1992fs} (cf. Equation \eqref{su2commutator}), for all $n\geq 2$. \\

Fixing some nonvanishing noncommutativity parameter $\theta$ and its corresponding angular momentum cutoff $L(\theta)$, so that $P_L(\theta)>0$, we may construct the second-order spherically deformed theory on $\mathcal{C}_0^\mathrm{in}$ as follows. We begin by defining the subspace
\begin{equation}
\Gamma_{L(\theta)} := \mathscr{C}_{L(\theta)} / \mathrm{ker}(\sigma_\Theta).
\end{equation}

\noindent which ensures that $\sigma_\Theta$ remains a well-defined symplectic form (cf. \cite{DMV:2026axdef}). We then algebraically quantize the symplectic space $(\Gamma_{L(\theta)},\sigma_\Theta)$ according to the procedure outlined in Section~\ref{SecAQFT}, which yields the corresponding Weyl algebra $\mathscr{W}_\Theta:=\mathscr{W}[\Gamma_{L(\theta)}]$, generated by elements $W_\Theta(f)$ ($f\in \Gamma_{L(\theta)}$) that fulfill the Weyl relations \eqref{WeylRelations} with respect to $\sigma_\Theta$. Accordingly, we define the quasi-free state
\begin{equation}
\label{DeformedLambdaState}
\omega_{\Lambda_\Theta}\left({W}_\Theta(f)\right) := e^{-\frac{1}{2}\Lambda_\Theta(f,f)}
\end{equation}

\noindent on $\mathscr{W}_\Theta$.

\begin{theorem}\label{TheoremDeformedState}
Let $\Lambda_\Theta$ be the second-order spherically deformed two-point function \eqref{SecondOrderDeformed2PF} and let $\mathscr{W}_\Theta:=\mathscr{W}[\Gamma_{L(\theta)}]$ be the Weyl algebra associated to the symplectic space $(\Gamma_{L(\theta)},\sigma_\Theta)$ for some $\theta\neq 0$ and $L\in\mathbb{N}$ such that $P_L(\theta) > 0$. Then, $\omega_{\Lambda_\Theta}$ properly defines a quasi-free algebraic state on $\mathscr{W}_\Theta$.
\end{theorem}

\noindent The proof of this statement is given in Appendix \ref{ProofDeformedState}. \\

Next, we recall that the undeformed two-point function $\Lambda$ and the undeformed symplectic form $\sigma$ are both invariant under affine dilations $\mathtt{D}$ along $\mathcal{C}_0^\mathrm{in}$ \cite{KPV:2021ea}. Furthermore, we observe that for all $l\leq L$, and hence $P_l(\theta)>0$, the second-order deformed two-point function $\Lambda_\Theta$ effectively corresponds to a positive rescaling of the retained angular modes. To make this precise, we define the mode-wise rescaling
\begin{equation}
    (\mathtt{R}_\theta f)_{lm}:=\sqrt{P_l(\theta)}\,f_{lm}
\end{equation}

\noindent for $f\in\Gamma_{L(\theta)}$. Accordingly, within the second-order approximation, we may rewrite the deformed two-point function $\Lambda_\Theta$ as
\begin{equation}
\label{RescalingRelation}
\Lambda_\Theta (f,h)
= \sum_{l=0}^L \sum_{m=-l}^l P_l(\theta)\,\chi_\Lambda(f_{lm},h_{lm})
= \sum_{l=0}^L \sum_{m=-l}^l \chi_\Lambda\big((\mathtt{R}_\theta f)_{lm},(\mathtt{R}_\theta h)_{lm}\big) = \Lambda(\mathtt{R}_\theta f,\mathtt{R}_\theta h),
\end{equation}

\noindent and similarly $\sigma_\Theta(f,h) = \sigma(\mathtt{R}_\theta f,\mathtt{R}_\theta h)$. Moreover, since $P_l(\theta)>0$ for all $l\leq L$, the map $\mathtt{R}_\theta$ is invertible on $\Gamma_{L(\theta)}$, so that it defines an isomorphism between $(\Gamma_{L(\theta)},\sigma_\Theta)$ and $(\Gamma_{L(\theta)},\sigma)$, which induces an isomorphism between the corresponding Weyl algebras via $W_\Theta(f)\mapsto W(\mathtt{R}_\theta f)$. Given that $\mathtt{R}_\theta$ merely rescales the coefficients $f_{lm}$ by positive constants, it commutes with the action of dilations $\mathtt{D}_t$, and hence, the $\mathtt{D}$-invariance of $\Lambda$ and $\sigma$ carries over to $\Lambda_\Theta$ and $\sigma_\Theta$. In particular, this yields the existence of an automorphic action $\tilde{\alpha}$ implementing $\mathtt{D}$ on $\mathscr{W}_\Theta$ \cite{KPV:2021ea} via
\begin{equation}
\tilde\alpha_t\left( W_\Theta(f) \right)= W_\Theta\left( \mathtt{D}_t f \right).
\end{equation}

Moreover, let us consider the corresponding GNS construction $(\mathscr{H}_{\Lambda_\Theta},\pi_{\Lambda_\Theta},\Psi_{\Lambda_\Theta})$ for the state $\omega_{\Lambda_\Theta}$ and restrict ourselves to the right von Neumann algebra $\mathscr{N}_{\Theta,\mathcal{R}}$, generated by operators $\pi_{\Lambda_\Theta}\left(W_\Theta(f)\right)$, for which the coefficients $f_{lm}$ of the test functions $f\in\Gamma_{L(\theta)}$ are compactly supported in $\mathbb{R}_-$, as before (cf. Section \ref{SecUndeformedRelEnt}). Given the relation \eqref{RescalingRelation} between $\Lambda_\Theta$ and $\Lambda$, the properties of the GNS construction $(\mathscr{H}_{\Lambda},\pi_{\Lambda},\Psi_{\Lambda})$ in the undeformed theory (cf. \cite{KPV:2021ea}) carry over to $(\mathscr{H}_{\Lambda_\Theta},\pi_{\Lambda_\Theta},\Psi_{\Lambda_\Theta})$. In particular, the automorphic action $\tilde\alpha$ is implemented in the GNS representation of $\omega_{\Lambda_\Theta}$ by a strongly continuous unitary action $\tilde{\mathtt{U}}$ on $\mathscr{H}_{\Lambda_\Theta}$, satisfying
\begin{equation}
\tilde{\mathtt{U}}_t\,\pi_{\Lambda_\Theta}\big(W_\Theta(f)\big)\Psi_{\Lambda_\Theta}
=
\pi_{\Lambda_\Theta}\big(\tilde\alpha_t(W_\Theta(f))\big)\Psi_{\Lambda_\Theta}
=
\pi_{\Lambda_\Theta}\big(W_\Theta(\mathtt{D}_tf)\big)\Psi_{\Lambda_\Theta},
\end{equation}

\noindent which leaves $\Psi_{\Lambda_\Theta}$ invariant. Similarly, $\omega_{\Lambda_\Theta}$ inherits the KMS property of $\omega_\Lambda$, i.e. it remains a KMS state with respect to $\tilde\alpha$ at inverse temperature $\beta = \tfrac{2\pi}{\kappa_0}$. Moreover, the GNS vector $\Psi_{\Lambda_\Theta}$ is cyclic and separating for $\mathscr{N}_{\Theta,\mathcal{R}}$, so that the modular operator $\tilde{\Delta}_\mathcal{R}$ is well-defined for $(\mathscr{N}_{\Theta,\mathcal{R}},\Psi_{\Lambda_\Theta})$. Accordingly, we may apply the modular KMS condition \cite{Borchers:1992cpt,SV:1996tomitaki,KPV:2021ea} and obtain the "same" modular operator 
\begin{equation}
\tilde{\Delta}_\mathcal{R}^{it} = \tilde{\mathtt{U}}_{\beta t}
\end{equation}

\noindent as in the undeformed setting (cf. \cite{BLS:2011wcrd,DMV:2026axdef}).

\section{Relative Entropy in the Spherically Deformed Theory}\label{SecDefRelEntResults}
Using the results from the previous section, we may now repeat the steps of Section \ref{SecUndeformedRelEnt} and explicitly compute the relative entropy between coherent states in the quadratic approximation of the deformed scaling limit theory, i.e. the QFT constructed by means of the second-order deformed scaling limit two-point function $\Lambda_\Theta$, restricted to the right portion $\mathcal{C}_0^{\mathrm{in},\mathcal{R}}$ of the ingoing null congruence. \\

More precisely, given some $f\in\Gamma_{L(\theta)}$ with $U$-support within $\mathbb{R}_-$, we define the coherent excitation
\begin{equation}
\label{DeformedCoherentState}
\omega_f^\Theta\big(W_\Theta(h)\big) := \omega_{\Lambda_\Theta}\big({W}_\Theta(f)^* W_\Theta(h) {W}_\Theta(f)\big).
\end{equation}

\noindent of $\omega_{\Lambda_\Theta}$, and for all $W_\Theta(h) \in \mathscr{W}_\Theta$ ($h\in\Gamma_{L(\theta)}$). The relative entropy between the state $\omega_{\Lambda_\Theta}$ and its coherent excitation $\omega_f^\Theta$ can then be computed explicitly using (cf. Section \ref{SecUndeformedRelEnt})
\begin{equation}
S^\text{rel}(\omega_{\Lambda_\Theta} | \omega_f^\Theta) = i \left.\frac{d}{dt}\right\vert_{t=0} \omega_{\Lambda_\Theta} \left( {W}_\Theta(-f) {W}_\Theta(f^t) \right),
\label{DefRelEntFormula}   
\end{equation}

\noindent which leads to the following result.

\begin{proposition} \label{PropDefRelEnt}
The relative entropy between the coherent states $\omega_{\Lambda_\Theta}$ and $\omega_f^\Theta$ ($f\in\Gamma_{L(\theta)}$) in the spherically deformed theory is, up to second order in the deformation parameter $\theta$, given by
\begin{equation}
S^\text{rel}(\omega_{\Lambda_\Theta} \vert \omega_f^\Theta) = S^\text{rel}(\omega_{\Lambda} \vert \omega_f) -\frac{\pi \theta^2r_0^2}{\rho^2} \int_{\mathcal{C}_0^{\mathrm{in},\mathcal{R}}} U (\partial_U f) \Delta_{\mathbb{S}^2} (\partial_U f)\, dU d\boldsymbol{\Omega}^2,
\label{DefRelEndResult}
\end{equation}
\end{proposition}

\noindent The proof of this statement is given in Appendix \ref{ProofDefRelEnt}. \\

In particular, following Lemma \ref{LemmaExpandedLambdaTheta}, the second-order relative entropy \eqref{DefRelEndResult} between the coherent states $\omega_{\Lambda_\Theta}$ and $\omega_f^\Theta$ of the deformed theory admits the decomposition
\begin{equation}
\label{ModeDecomposedRelativeEntropy}
S^\text{rel}(\omega_{\Lambda_\Theta} \vert \omega_f^\Theta)
= \sum_{l=0}^L \sum_{m=-l}^l P_l(\theta)\,S^{\mathrm{rel}}_{0,lm},
\end{equation}

\noindent into angular momentum modes
\begin{equation}
S^{\mathrm{rel}}_{0,lm}
:= -2\pi r_0^2 \int_{\mathbb{R}_-} U\,(\partial_U f_{lm})^2\,dU
\geq 0,
\end{equation}

\noindent for $f\in\Gamma_{L(\theta)}$ with $f_{lm}\in C_0^\infty(\mathbb{R}_-)$. Given that $P_l(\theta) > 0$ for all angular momentum sectors $l \leq L$, this proves that the total relative entropy $S^\text{rel}(\omega_{\Lambda_\Theta} \vert \omega_f^\Theta)$ remains positive. We would like to point out that a similar mode-wise decomposition of an entropic quantity has also emerged in recent results for the fermionic entanglement entropy in black hole spacetimes by Finster and Lottner \cite{FL:2023fbh}, where it is argued that the total entropy is given by the sum of the individual contributions by all occupied angular momentum modes on the horizon. \\

Moreover, let us consider the special case where $f$ is independent of angular coordinates $\boldsymbol{\Omega}$. In terms of the mode decomposition, this corresponds to a coherent excitation that only contains contributions from the $l=0$ sector, which describes an excitation that is evenly distributed over the entire sphere $\mathbb{S}^2$. In this case, all additional second-order corrections in $\theta$ vanish trivially since $S^{\mathrm{rel}}_{0,lm} = 0$ for $l\neq 0$ and $P_0(\theta) = 1$. Mathematically, this is a consequence of the generalized Rieffel product $\star_\Theta$ being unital \cite{Much:2025genrd} (cf. \cite{DMV:2026axdef}), or equivalently, $\Delta_{\mathbb{S}^2}Y_{00}=0$. For coherent excitations with nontrivial higher angular momentum contributions, however, the second-order corrections lower the relative entropy $S^\text{rel}(\omega_{\Lambda_\Theta} \vert \omega_f^\Theta)$ compared to its undeformed counterpart $S^\text{rel}(\omega_{\Lambda} \vert \omega_f)$. In fact, for each fixed $f\in\Gamma_{L(\theta)}$, this follows directly from the mode decomposition \eqref{ModeDecomposedRelativeEntropy}, since $0<P_l(\theta)\leq 1$ and $S^{\mathrm{rel}}_{0,lm}\geq0$ for all retained angular momentum sectors in $\Gamma_{L(\theta)}$. Consequently, the corresponding coherent excitations $\omega_f^\Theta$ become less distinguishable from the reference state $\omega_{\Lambda_\Theta}$ than their counterparts in the undeformed theory. \\

Physically, this behaviour reflects the finite angular resolution of the second-order approximation of the spherically deformed theory. Indeed, the angular momentum cutoff~$L(\theta)$ restricts the admissible test functions to finitely many angular momentum sectors, thereby limiting the angular localization of the corresponding observables and coherent excitations. Within the retained sectors, the spherical deformation increasingly suppresses contributions from higher angular momenta $l\in\mathbb{N}$ through the factors~$P_l(\theta)<1$, thereby reinforcing the reduced distinguishability between the states $\omega_f^\Theta$ and $\omega_{\Lambda_\Theta}$. \\

Moreover, we observe that the second-order correction terms in Proposition \ref{PropDefRelEnt} carry the factor $\tfrac{\theta^2}{\rho^2}$, where $\rho$ geometrically corresponds to the radius of the sphere subject to the deformation. Recalling that $\theta$ is of the order of the Planck length $\ell_P$, this means that the strength of the noncommutative effects depends on the relative scale of $\ell_P$ with respect to the radius $\rho$ of the deformed sphere. In particular, while the perturbative second-order expansion in $\theta$ presupposes that $\theta^2\ll\rho^2$, the relative magnitude of the individual mode-wise corrections only remains small when requiring $\theta^2\,l(l+1)\ll\rho^2$. To reliably quantify the noncommutative effects beyond this perturbative regime, one would naturally need to take higher orders in $\theta$ into account, as well. \\

\begin{figure}[h!]
\centering
\includegraphics[width=0.59\textwidth]{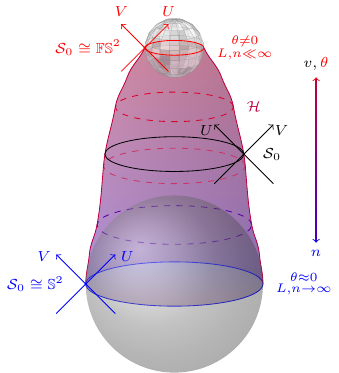}
\caption{\justifying \small{Schematic diagram of the emergence of a (partial) noncommutative geometry during the late stage of black hole evaporation. The outer trapping horizon $\mathcal{H}$ is shown as a timelike surface, with local double null coordinates $(U,V)$ affinely parametrizing in- and outgoing null geodesic congruences. For visual clarity, we adopt the flat-space convention of drawing null hypersurfaces with $45^\circ$ inclination, which makes the outgoing null congruence appear to be expanding. On an outer trapping horizon, however, the outgoing expansion vanishes, so that a faithful illustration should rather depict the outgoing null congruence as an upright cylinder. Since the hypersurface would appear timelike in such a picture, we opt for this more intuitive depiction and emphasize the illustrative nature of the figure. Suppressing one spatial dimension (except for the explicit illustrations of the initial and final stages), each circular slice of $\mathcal{H}$ corresponds to a choice of horizon cross section $\mathcal{S}_0$ at advanced time $v_0$ and radius $r_0$. At early times, noncommutativity is negligible, i.e. $\theta \approx 0 \Leftrightarrow n \to \infty \Leftrightarrow L \rightarrow \infty$ (depicted in blue), so that $\mathcal{S}_0\cong\mathbb{S}^2$, explicitly represented by a smooth, greyed out sphere at the initial horizon cross section. As the black hole evaporates, the radius decreases and noncommutativity becomes relevant, i.e. $\theta \neq 0 \Leftrightarrow n\ll\infty \Leftrightarrow L\ll\infty$ (depicted in red), so that the horizon cross section is effectively described by the fuzzy sphere $\mathbb{FS}^2$ in the sense of Madore \cite{Madore:1992fs}, visualized as a discretized sphere with finite resolution.}}
\label{LateStageDiagram}
\end{figure}

More generally, we argue that meaningful choices of $\rho$ correspond to geometrically distinguished spheres in the spacetime manifold $\mathcal{M}\cong\mathcal{L}\times\mathbb{S}^2$, such as the horizon cross section $\mathcal{S}_0\subset\mathcal{H}$, which is a topological sphere with radius $\rho=r_0$. This choice yields an effective description of the horizon cross section $\mathcal{S}_0\cong\mathbb{S}^2$ in terms of the noncommutative geometry of the fuzzy sphere. Accordingly, the second-order construction provides an approximate description of a QFT on the corresponding partially noncommutative background (see also \cite{Dolan:2005qbh,SheikhJabbari:2006fuzz}). Hence, for fixed angular momentum sectors, the noncommutative corrections are expected to become increasingly relevant during the late stages of black hole evaporation, as illustrated in Figure~\ref{LateStageDiagram}, when the Planck length becomes nonnegligible with respect to the size of the horizon cross section\footnote{Note, however, that due to the perturbative nature of our construction, the results do not extend across the full Planck-scale regime.}. Correspondingly, in the commutative limit $\theta\rightarrow 0$, the angular momentum cutoff $L(\theta)$ tends to infinity by construction, while the mode-dependent factors $P_l(\theta)$ approach unity within each angular momentum sector $l$. Consequently, for any test function $f\in\Gamma_{L(\theta)}$, the relative entropy \eqref{DefRelEndResult} consistently converges to its counterpart from the undeformed theory, i.e. $\lim_{\theta\rightarrow 0} S^\mathrm{rel}(\omega_{\Lambda_\Theta}\vert\omega_f^\Theta) = S^\mathrm{rel}(\omega_\Lambda\vert\omega_f)$. \\

Interestingly, in the distinguished case $\rho=r_0$, the relative entropy of the deformed theory takes the specific form
\begin{equation}
S^\text{rel}(\omega_{\Lambda_\Theta} \vert \omega_f^\Theta)
= -2\pi \sum_{l=0}^L \sum_{m=-l}^l
\left(r_0^2-\frac{\theta^2}{2}l(l+1)\right)
\int_{\mathbb{R}_-} U\,(\partial_U f_{lm})^2\,dU.
\end{equation}

\noindent Comparing this expression with its undeformed counterpart, we observe that the area proportionality of the relative entropy derived in \cite{KPV:2021ea} (see also \cite{DFGMMP:2024dS,DM:2025sce,DMV:2026axdef}) acquires mode-dependent Planck-scale corrections. More precisely, the relative entropy $S^\text{rel}(\omega_\Lambda\vert\omega_f)$ in the undeformed theory carries the area factor $\mathcal{A}_0 = 4\pi r_0^2$ \cite{KPV:2021ea}. In the spherically deformed theory, however, the mode-decomposition \eqref{ModeDecomposedRelativeEntropy} of the relative entropy $S^\text{rel}(\omega_{\Lambda_\Theta} \vert \omega_f^\Theta)$ carries the mode-dependent effective area factors
\begin{equation}
\mathcal{A}_l^\mathrm{eff}(\theta)
:= P_l(\theta)\,\mathcal{A}_0 = \mathcal{A}_0 - 2\pi\theta^2 l(l+1) > 0.
\end{equation}

\noindent which remain positive for the retained angular momentum sectors $l\leq L$. In particular, the contribution of the $l=0$ mode remains unchanged, whereas the higher angular momentum sectors acquire negative Planck-scale correction terms proportional to $\theta^2\,l(l+1)$, which are \emph{independent} of the horizon radius $r_0$. \\

Alternatively, we may view the effective area factors $\mathcal{A}_l^\mathrm{eff}(\theta)$ as eigenvalues of an effective area operator $\hat{\mathcal{A}}_\Theta$, which is up to second order in $\theta$ given by
\begin{equation}
\label{AreaOperator}
\hat{\mathcal{A}}_\Theta := \mathcal{A}_0 \mathbbm{1} + 2\pi\theta^2\Delta_{\mathbb{S}^2}.
\end{equation}

\noindent Since $\Delta_{\mathbb{S}^2}Y_{lm}=-l(l+1)Y_{lm}$, the spherical harmonics $Y_{lm}$ are eigenfunctions of $\hat{\mathcal{A}}_\Theta$, with eigenvalues $\mathcal{A}_l^\mathrm{eff}(\theta)$ for the retained angular momentum sectors $l\leq L$. Accordingly, we may rewrite the relative entropy from Proposition \ref{PropDefRelEnt} (for $\rho = r_0$) as
\begin{equation}
\label{RelEntAreaOperator}
S^\text{rel}(\omega_{\Lambda_\Theta}\vert\omega_f^\Theta) = -\frac{1}{2}\int_{\mathbb{R}_-}U\,\big\langle\partial_Uf \mid \hat{\mathcal{A}}_\Theta\,\partial_Uf\big\rangle_{\mathbb{S}^2}\,dU,
\end{equation}

\noindent where $\langle \cdot \mid \cdot\rangle_{\mathbb{S}^2}$ denotes the scalar product on $L^2(\mathbb{S}^2,d\boldsymbol\Omega^2)$. \\

To further relate the effective area operator to the noncommutative geometry of the fuzzy sphere discussed in Section \ref{SecGeomS2}, let us recall the deformed commutator from Definition \ref{DefDeformedCommutator}, and compute its second-order expansion for some $f\in\Gamma_{L(\theta)}$, i.e.
\begin{equation}
[X^A,f]_\Theta
= -2i\theta\,\Pi^{ab}\partial_aX^A\,\partial_bf
+\mathcal{O}(\theta^3).
\end{equation}

\noindent Applying the same relation once more, a direct computation yields the Casimir relation
\begin{equation}
\big[X_A,[X^A,f]_\Theta\big]_\Theta
= -4\theta^2\Delta_{\mathbb{S}^2}f
+\mathcal{O}(\theta^3).
\end{equation}

\noindent Consequently, the effective area operator \eqref{AreaOperator} can equivalently be expressed as
\begin{equation}
\label{AreaOperatorCasimir}
\hat{\mathcal{A}}_\Theta f
= \mathcal{A}_0 f-\frac{\pi}{2}\big[X_A,[X^A,f]_\Theta\big]_\Theta
+\mathcal{O}(\theta^3).
\end{equation}

\noindent Furthermore, a direct computation using the second-order product expansion \eqref{FirstOrderMuchProduct} gives (again, for $\rho=r_0$)
\begin{equation}
X_A\star_\Theta X^A
=r_0^2-\theta^2+\mathcal{O}(\theta^3).
\end{equation}

\noindent Hence, the effective area factor corresponding to the $l=1$ mode takes the form
\begin{equation}
\mathcal{A}_1^\mathrm{eff}(\theta)
=4\pi\left(X_A\star_\Theta X^A\right)
+\mathcal{O}(\theta^3).
\end{equation}

In other words, the mode-dependent effective area corrections are determined, up to second order in $\theta$, by the eigenvalues of the rotational Casimir operator (cf. \cite{Madore:1992fs,Kimura:2001fuzzy,KSG:2014ent}), whose action is given by the sum over the double deformed commutator in \eqref{AreaOperatorCasimir}. Moreover, in the sector $l=1$, the effective area factor is determined by $X_A\star_\Theta X^A$, i.e. by the deformed counterpart of the classical squared radius $X_AX^A=r_0^2$. The relative entropy thus provides a test of the idea that replacing the pointwise product by a star product amounts to replacing the classical geometry by a quantum geometry. The input is a near-horizon QFT and the star product on the corresponding horizon cross section, and the output is an entropy-area relation with the classical area replaced by the spectrum of the operator~\eqref{AreaOperatorCasimir}. We emphasize, however, that $\hat{\mathcal{A}}_\Theta$ acts on the angular profiles of test functions in $\Gamma_{L(\theta)}$, rather than on states of a quantized geometry, so that the $\mathcal{A}_l^\mathrm{eff}(\theta)$ are effective resolution-dependent area corrections, primarily valid for $\theta^2 l (l+1) \ll r_0^2$. We therefore regard the effective area corrections as a nontrivial consistency check of the geometric interpretation of the spherical deformation and its relation to the fuzzy sphere, not as a proof, and we do not explicitly identify $\hat{\mathcal{A}}_\Theta$ with geometric area operators obtained by quantizing gravitational degrees of freedom (see, e.g. \cite{Wieland:2017fock, ABCK:1998qgbh, Perez:2004lqg}) or with geometric observables constructed on quantum spacetime (cf. \cite{Bahns:2011qg}).

\section{Discussion and Outlook}\label{DiscussionOutlook}
In this work, we introduced \emph{spherical deformations}, a method to effectively implement a noncommutative spherical geometry into the background of a QFT. More specifically, the construction employs the generalized Rieffel product (cf. \cite{Much:2021mdga,Much:2025genrd}), which is defined via the canonical Poisson structure on $\mathbb{S}^2$, and reproduces the characteristic coordinate commutation relations of Madore's fuzzy sphere (cf. \cite{Madore:1992fs}), see Section \ref{SecGeomS2} and \cite{Much:2025genrd}. \\

More precisely, we expanded the generalized Rieffel product on $\mathbb{S}^2$ up to second order in $\theta$ and applied it to the scaling limit of a Hadamard two-point function for a free scalar QFT near the FOTH of a spherically symmetric spacetime. The resulting spherically deformed two-point function $\Lambda_\Theta$ admits an angular momentum decomposition with mode-dependent factors $P_l(\theta)$ that correspond to novel noncommutative corrections. Requiring positivity of $\Lambda_\Theta$ imposes a $\theta$-dependent angular momentum cutoff $L(\theta) < \infty$, which confines the deformed theory to finitely many angular momentum sectors. This truncation parallels Madore's construction of the fuzzy sphere \cite{Madore:1992fs}, whose corresponding matrix algebras are similarly restricted to angular momentum sectors $l\leq n-1$. In particular, if we identify $L=n-1$, the upper bound \eqref{UpperBoundTheta} for the deformation $\theta$ is compatible with Madore's noncommutativity scale. \\

Subsequently, we study the relative entropy between the quasi-free state defined by the deformed two-point function $\Lambda_\Theta$ and its coherent excitations. The resulting expression admits a mode-wise decomposition, where the individual angular momentum modes are weighted by the mode-dependent factors $P_l(\theta)$. In particular, the $l=0$ sector remains unaffected by the spherical deformation, whereas higher angular momentum contributions are increasingly suppressed. Consequently, for each choice of coherent excitation, the relative entropy in the deformed theory is smaller than its counterpart in the undeformed setting, implying that coherent excitations with nontrivial angular dependence become less distinguishable from the reference state. This behaviour is closely related to the finite angular resolution imposed by the angular momentum cutoff $L(\theta)$, which restricts the angular localization of the theory's observables and coherent excitations. Nonetheless, the overall positivity of the total relative entropy in the deformed theory is preserved by the positivity condition $P_L(\theta)>0$. \\

Within the second-order approximation in $\theta$, the mode-wise corrections arising due to the spherical deformation carry the factor $-\frac{\theta^2}{2\rho^2}l(l+1)$. Consequently, the corrections vanish for $\theta\rightarrow 0$ and for $\rho\rightarrow\infty$, corresponding to the commutative limit and to the Planck length $\ell_P$ becoming negligible compared to $\rho$, respectively. For the geometrically distinguished choice $\rho=r_0$, the area proportionality of the relative entropy (cf. \cite{KPV:2021ea}) acquires mode-dependent effective area factors $\mathcal{A}_l^\mathrm{eff}(\theta)=\mathcal{A}_0-2\pi\theta^2l(l+1)$, where $\mathcal{A}_0=4\pi r_0^2$ denotes the surface area of the horizon cross section $\mathcal{S}_0$. In particular, we observe that the corrections with respect to the undeformed theory are independent of $\mathcal{A}_0$. As for all of the results presented in this work, the correction terms proportional to $\theta^2$ are expected to be negligible for macroscopic horizons, while they may become significant for microscopic horizons with $r_0$ approaching $\ell_P$, which may occur during the late stage of black hole evaporation. \\

More generally, the mode-wise decomposition of the relative entropy $S^\text{rel}(\omega_{\Lambda_\Theta} \vert \omega_f^\Theta)$ in the spherically deformed theory is reminiscent of recent results on the fermionic entanglement entropy of Schwarzschild black holes, see \cite{FL:2023fbh}. There, the total entropy is interpreted as the sum of the individual contributions by all occupied angular momentum modes on the horizon. Furthermore, the relation between the relative entropy and the horizon area allows for a comparison with loop quantum gravity, where a single puncture of spin $j$ carries the area $8\pi\gamma\ell_P^2\sqrt{j(j+1)}$, see \cite{ABCK:1998qgbh,Perez:2004lqg}. Indeed, for $\rho=r_0$ the matrices $J^A$ in~\eqref{su2commutator} satisfy
$J_AJ^A=4\theta^2 j(j+1)=r_0^2$ with $j=\tfrac{n-1}{2}$, so that
\begin{equation}
\label{LQGComparison}
\mathcal{A}_0 = 4\pi r_0^2 = 8\pi\,\theta r_0\,\sqrt{j(j+1)} ,
\end{equation}

\noindent which has the same form upon identifying $\gamma\ell_P^2$ with $\theta r_0$. This correspondence concerns a single puncture of large spin and presupposes $\theta r_0\sim\ell_P^2$ rather than a fixed $\theta\sim\ell_P$. The mode-dependent corrections $-2\pi\theta^2 l(l+1)$ have no immediate counterpart in the loop quantum gravity area spectrum. \\

It is also instructive to compare the present results with those obtained for axisymmetric bifurcate Killing horizons in the companion paper \cite{DMV:2026axdef}. Both approaches deform a QFT associated with a geometric horizon and compute the relative entropy between coherent states of the respective theory. The precise deformation procedures, however, are constructed with respect to fundamentally different background geometries. In the axisymmetric case, a formal star product is considered, which is generated by the commuting actions of affine dilations along the null generators and rotations about the axis of symmetry. In the present work, the partial generalized Rieffel deformation, which is considered up to second order in $\theta$, acts exclusively with respect to the spherical horizon cross section, leaving the dependence on the null coordinate $U$ unaffected. In particular, this difference becomes apparent when examining the noncommutative corrections to the relative entropy. While the second-order correction in the axisymmetric case is nonnegative, the corresponding corrections in the present case are nonpositive, since $\Delta_{\mathbb{S}^2}$ is nonpositive on $L^2(\mathbb{S}^2,d\boldsymbol{\Omega}^2)$. This difference may stem from the distinct geometric directions underlying the two constructions, as the spherical deformation acts on two purely spatial angular directions, whereas the axisymmetric deformation in \cite{DMV:2026axdef} couples an angular and a lightlike direction. \\

Before concluding, we briefly comment on a related idea presented in \cite{MP:2010qh}, where a stationary spherically symmetric Einstein-Klein-Gordon system is restricted to the Killing horizon and canonically quantized. The resulting reduced theory yields quantized chiral currents whose coherent states are thermal at the Hawking temperature. Moreover, the authors derive thermodynamic quantities such as energy and entropy, which reproduce the classical quantities of black hole thermodynamics only for a specific choice of the horizon radius $r_0$ \cite{MP:2010qh}. In contrast, our method effectively implements a noncommutative spherical geometry strongly resembling the fuzzy sphere into the background of a free scalar QFT near the outer trapping horizon of a general spherically symmetric spacetime. Rather than quantizing gravitational degrees of freedom directly, we deform the angular sector of the theory and compute correction terms for the relative entropy between coherent states. This provides a conceptually distinct algebraic perspective on quantum aspects of black hole horizons in a more general geometric setting. \\

As a final remark, we highlight several open questions. Given that the second-order corrections have opposite signs in the present case and the related approach \cite{DMV:2026axdef}, it is important to study further deformations in curved spacetime that act on more than just spatial directions, or one spatial and one null direction, respectively. Moreover, following earlier works on thermal equilibrium states in flat noncommutative spacetimes \cite{LS:2016defkms}, one may ask whether the KMS property of the deformed state, which here follows from $\mathtt{R}_\theta$ commuting with the affine dilations $\mathtt{D}$, still holds for generalized Rieffel deformations that do not commute with the time evolution of the respective spacetime. Finally, it would be interesting to explore the implications of (generalized) Rieffel deformations for measurement theory in QFT, as proposed in \cite{FV:2020m}, with \cite{Andersson:2014defm} offering a first step in this direction. This would further clarify the quantum information theoretic implications of the reduced distinguishability of coherent states obtained in this work.

\section*{Acknowledgements}
The authors would like to thank Markus Fröb for very helpful consultations on various aspects of this work. PD would also like to thank Maria Alberti, Rishabh Ballal, \linebreak Helena García, Daan Janssen, Robert Kirschstein, and Benedikt Reible for productive discussions during earlier stages of the project. RV is grateful to the Max Planck Institute for Mathematics in the Sciences for temporarily providing digital services.

\appendix
\section{Appendix}
\subsection{Proof of Theorem \ref{ThmDeformedScalingLimit}}\label{ProofSphDef}

In order to prove the required statement, it is helpful to first prove the following lemma.

\begin{lemma}\label{LemmaSecondOrderSphereProduct}
For the generalized Rieffel product $\star_\Theta$ of any two smooth functions $f,h\in C^\infty(\mathbb{S}^2)$ on the sphere $\mathbb{S}^2$, it holds that
\begin{equation}
\int_{\mathbb{S}^2} (f \star_\Theta h) \, d\boldsymbol{\Omega}^2 = \int_{\mathbb{S}^2} \left( f \, h + \frac{\theta^2}{2\rho^2} (f\,\Delta_{\mathbb{S}^2}h) \right) \, d\boldsymbol{\Omega}^2 + \mathcal{O}(\theta^3).
\end{equation}
\end{lemma}

\noindent \textbf{Proof.} Denoting by $\mathring{\nabla}$ the covariant derivative on $\mathbb{S}^2$, we recall the second-order expansion formula (cf. Lemma \ref{FirstOrderCorollaryZ})
\begin{equation}
(f \star_\Theta h)(\boldsymbol{\Omega}) = f(\boldsymbol{\Omega}) h(\boldsymbol{\Omega}) - i\Theta^{ab}(\vartheta) \partial_a f(\boldsymbol{\Omega}) \partial_b h(\boldsymbol{\Omega}) - \frac{1}{2} \Theta^{ab}(\vartheta) \Theta^{cd}(\vartheta) \mathring{\nabla}_a \partial_c f(\boldsymbol{\Omega}) \mathring{\nabla}_b \partial_d h(\boldsymbol{\Omega}) + \mathcal{O}(\theta^3).
\end{equation}

\noindent Moreover, we recall that on $\mathbb{S}^2$, $\Theta^{ab}$ is given in terms of the Poisson bivector \eqref{PoissonAngularCoordinates}, i.e.
\begin{equation}
\Theta^{ab}(\vartheta) = \frac{\theta}{\rho} \begin{pmatrix}
0 & \csc\vartheta \\
-\csc\vartheta & 0
\end{pmatrix}.
\end{equation}

\noindent In particular, we observe that in the case of $\mathbb{S}^2$, $\Theta^{ab}$ coincides with the (inverse) volume tensor $\mathring{\epsilon}^{ab}$ (cf. \cite{Wald:1984gr}) of the unit sphere, up to the scale-dependent factor $\tfrac{\theta}{\rho}$ i.e.
\begin{equation}
\label{ThetaEpsilonRelation}
    \Theta^{ab} = \frac{\theta}{\rho} \mathring{\epsilon}^{ab}.
\end{equation}

We now want to prove that the first order term of the integral $\int_{\mathbb{S}^2} (f \star_\Theta h) \, d\boldsymbol{\Omega}^2$ vanishes for all $f,h\in C^\infty(\mathbb{S}^2)$. Therefore we consider the expression
\begin{equation}
\begin{aligned}
I_1(f,h) = -i\int_{\mathbb{S}^2} \Theta^{ab}(\vartheta) \,\partial_af(\boldsymbol{\Omega})\,\partial_b\,h(\boldsymbol{\Omega})\,d\boldsymbol{\Omega}^2
\end{aligned}
\end{equation}

\noindent which we can rewrite as
\begin{equation}
\label{Integrand1}
I_1(f,h) = -\frac{i\theta}{\rho}\int_{\mathbb{S}^2} \mathring{\epsilon}^{ab} \,\mathring{\nabla}_a f\,\mathring{\nabla}_b h\, d\boldsymbol{\Omega}^2,
\end{equation}

\noindent where we have used Equation \eqref{ThetaEpsilonRelation} and the fact that $\partial_a f = \mathring{\nabla}_a f$ for all scalar functions $f\in C^\infty(\mathbb{S}^2)$. Furthermore, we use that for smooth $h\in C^\infty(\mathbb{S}^2)$, its corresponding Hessian is symmetric \cite{Lee:2012mfld}, i.e. $\mathring{\nabla}_a \mathring{\nabla}_b \,h = \mathring{\nabla}_b \mathring{\nabla}_a \,h$, so that its contraction with the antisymmetric volume tensor $\mathring{\epsilon}^{ab}$ vanishes, i.e.
\begin{equation}
\mathring{\epsilon}^{ab}\,\mathring{\nabla}_a \mathring{\nabla}_b \,h = 0.
\end{equation}

\noindent This allows us to add zero to the integrand in Expression \eqref{Integrand1} as
\begin{equation}
I_1(f,h) = -\frac{i\theta}{\rho}\int_{\mathbb{S}^2} \big( \mathring{\epsilon}^{ab} \,\mathring{\nabla}_a f\,\mathring{\nabla}_b h + f \, \mathring{\epsilon}^{ab}\,\mathring{\nabla}_a \mathring{\nabla}_b \,h \big)\, d\boldsymbol{\Omega}^2,
\end{equation}

\noindent which can be reexpressed as
\begin{equation}
\begin{aligned}
I_1(f,h) &= -\frac{i\theta}{\rho}\int_{\mathbb{S}^2} \big( (\mathring{\nabla}_a f) \mathring{\epsilon}^{ab} \mathring{\nabla}_b h + f \,\mathring{\nabla}_a (\mathring{\epsilon}^{ab} \, \mathring{\nabla}_b \,h) \big)\, d\boldsymbol{\Omega}^2, \\
&= -\frac{i\theta}{\rho}\int_{\mathbb{S}^2} \mathring{\nabla}_a \big( f\,(\mathring{\epsilon}^{ab} \mathring{\nabla}_b h) \big)\, d\boldsymbol{\Omega}^2,
\end{aligned}
\end{equation}

\noindent where we have used that $\mathring{\nabla}_a \mathring{\epsilon}^{ab} = 0$ \cite{Wald:1984gr}, together with the reverse Leibniz rule. In other words, the first order term of the integral $\int_{\mathbb{S}^2} (f \star_\Theta h) \, d\boldsymbol{\Omega}^2$ can be rewritten as the integral of the divergence of the vector field $f\,\mathring{\epsilon}^{ab} \mathring{\nabla}_b h$ over $\mathbb{S}^2$. Given that $\mathbb{S}^2$ is a compact manifold without boundary, Stokes' theorem yields that the integral must vanish (cf. \cite{Lee:2012mfld}), i.e.
\begin{equation}
-i\int_{\mathbb{S}^2} \Theta^{ab} \,\partial_af\,\partial_b\,h\,d\boldsymbol{\Omega}^2 = 0.
\end{equation}

Next, we consider the second-order contribution to the integral $\int_{\mathbb{S}^2} (f \star_\Theta h) \, d\boldsymbol{\Omega}^2$. Explicitly, this expression takes the form
\begin{equation}
I_2(f,h) = -\frac{1}{2} \int_{\mathbb{S}^2} \Theta^{ab}(\vartheta) \Theta^{cd}(\vartheta) \mathring{\nabla}_a \partial_c f(\boldsymbol{\Omega}) \mathring{\nabla}_b \partial_d h(\boldsymbol{\Omega})\,d\boldsymbol{\Omega}^2,
\end{equation}

\noindent which we can rewrite as
\begin{equation}
\label{Integral2nd}
I_2(f,h) = -\frac{\theta^2}{2\rho^2} \int_{\mathbb{S}^2} \mathring{\epsilon}^{ab}\, \mathring{\epsilon}^{cd}\, \mathring{\nabla}_a \mathring{\nabla}_c f\, \mathring{\nabla}_b \mathring{\nabla}_d \,h\,d\boldsymbol{\Omega}^2,
\end{equation}

\noindent in analogy to the previous case. Working in two dimensions, we may employ the contraction identity \cite{Wald:1984gr}
\begin{equation}
    \mathring{\epsilon}^{ab}\,\mathring{\epsilon}_{cd} = 2\,\delta^{[a}{}_{c}\,\delta^{b]}{}_{d} = \delta^a{}_c\,\delta^b{}_d-\delta^b{}_c\,\delta^a{}_d,
\end{equation}

\noindent from which we obtain
\begin{equation}
\mathring{\epsilon}^{ab}\,\mathring{\epsilon}^{cd} = \mathring{g}^{ac}\mathring{g}^{bd}-\mathring{g}^{ad}\mathring{g}^{bc},
\end{equation}

\noindent where $\mathring{g}$ denotes the (inverse) metric on $\mathbb{S}^2$. Consequently, we may rewrite the integrand of Expression \eqref{Integral2nd} as
\begin{equation}
\label{Integrand2}
    \mathring{\epsilon}^{ab}\, \mathring{\epsilon}^{cd}\, \mathring{\nabla}_a \mathring{\nabla}_c f\, \mathring{\nabla}_b \mathring{\nabla}_d \,h = \Delta_{\mathbb{S}^2} f\,\Delta_{\mathbb{S}^2} h - \mathring{\nabla}_a \mathring{\nabla}_c f \, \mathring{\nabla}^a \mathring{\nabla}^c h.
\end{equation}

\noindent In order to evaluate the first term, let us first consider the integral
\begin{equation}
\int_{\mathbb{S}^2} \mathring{\nabla}_a \big( (\mathring{\nabla}^a f) \Delta_{\mathbb{S}^2} h \big) \, d\boldsymbol{\Omega}^2 = 0,
\end{equation}

\noindent which vanishes due to Stokes' theorem, as before. By the Leibniz rule, however, the integral can be written as
\begin{equation}
\int_{\mathbb{S}^2} \big( \Delta_{\mathbb{S}^2} f\,\Delta_{\mathbb{S}^2} h + (\mathring{\nabla}^a f) \mathring{\nabla}_a \Delta_{\mathbb{S}^2} h \big) \, d\boldsymbol{\Omega}^2 = 0,
\end{equation}

\noindent which yields that
\begin{equation}
    \int_{\mathbb{S}^2} \Delta_{\mathbb{S}^2} f\,\Delta_{\mathbb{S}^2} h  \, d\boldsymbol{\Omega}^2 = - \int_{\mathbb{S}^2} (\mathring{\nabla}^a f) \mathring{\nabla}_a \Delta_{\mathbb{S}^2} h \, d\boldsymbol{\Omega}^2.
\end{equation}

\noindent Similarly, we can consider the integral
\begin{equation}
0 = \int_{\mathbb{S}^2} \mathring{\nabla}^a \big( f \mathring{\nabla}_a \Delta_{\mathbb{S}^2} h \big) \, d\boldsymbol{\Omega}^2 = \int_{\mathbb{S}^2} \big( (\mathring{\nabla}^a f) \mathring{\nabla}_a \Delta_{\mathbb{S}^2} h + f \Delta_{\mathbb{S}^2} \Delta_{\mathbb{S}^2} h \big) \, d\boldsymbol{\Omega}^2,
\end{equation}

\noindent in order to show that
\begin{equation}
\int_{\mathbb{S}^2} \Delta_{\mathbb{S}^2} f\,\Delta_{\mathbb{S}^2} h  \, d\boldsymbol{\Omega}^2 = - \int_{\mathbb{S}^2} (\mathring{\nabla}^a f) \mathring{\nabla}_a \Delta_{\mathbb{S}^2} h \, d\boldsymbol{\Omega}^2 = \int_{\mathbb{S}^2} f \,\Delta_{\mathbb{S}^2}^2 h \, d\boldsymbol{\Omega}^2.
\end{equation}

\noindent Regarding the second term in Expression \eqref{Integrand2}, we repeat the same steps as above to rewrite
\begin{equation}
\int_{\mathbb{S}^2} \mathring{\nabla}_a \mathring{\nabla}_c f \, \mathring{\nabla}^a \mathring{\nabla}^c h \, d\boldsymbol{\Omega}^2 = - \int_{\mathbb{S}^2}  (\mathring{\nabla}^c f) \, \mathring{\nabla}_a \mathring{\nabla}_c \mathring{\nabla}^a  h \, d\boldsymbol{\Omega}^2.
\end{equation}

\noindent Then, we recall that (cf. \cite{Wald:1984gr})
\begin{equation}
\begin{aligned}
    \mathring{\nabla}_a \mathring{\nabla}_c \mathring{\nabla}^a  h &= \mathring{\nabla}_c \mathring{\nabla}_a \mathring{\nabla}^a h - R_{acd}{}^a \, \mathring{\nabla}^d h \\
    &= \mathring{\nabla}_c \, \Delta_{\mathbb{S}^2} h + R_{cad}{}^a \, \mathring{\nabla}^d h \\
    &= \mathring{\nabla}_c \,\Delta_{\mathbb{S}^2} h + R_{cd} \, \mathring{\nabla}^d h,
    \end{aligned}
\end{equation}

\noindent and use the convenient fact that $R_{cd} = \mathring{g}_{cd}$ on the unit sphere $\mathbb{S}^2$ \cite{Lee:2012mfld}, which leads to
\begin{equation}
\int_{\mathbb{S}^2} \mathring{\nabla}_a \mathring{\nabla}_c f \, \mathring{\nabla}^a \mathring{\nabla}^c h \, d\boldsymbol{\Omega}^2 = - \int_{\mathbb{S}^2} (\mathring{\nabla}^c f) \, \mathring{\nabla}_c \big( \Delta_{\mathbb{S}^2} h +  h \big) \, d\boldsymbol{\Omega}^2.
\end{equation}

\noindent In analogy to the previous arguments, we now consider the integral
\begin{equation}
0 = \int_{\mathbb{S}^2} \mathring{\nabla}^c \big( f\, \mathring{\nabla}_c (\Delta_{\mathbb{S}^2} h + h) \big) \, d\boldsymbol{\Omega}^2 = \int_{\mathbb{S}^2} \Big( (\mathring{\nabla}^c f) \, \mathring{\nabla}_c \big( \Delta_{\mathbb{S}^2} h +  h \big) + f \,\Delta_{\mathbb{S}^2} \big( \Delta_{\mathbb{S}^2} h +  h \big)\Big) \, d\boldsymbol{\Omega}^2,
\end{equation}

\noindent from which we conclude that
\begin{equation}
\int_{\mathbb{S}^2} \mathring{\nabla}_a \mathring{\nabla}_c f \, \mathring{\nabla}^a \mathring{\nabla}^c h \, d\boldsymbol{\Omega}^2 = - \int_{\mathbb{S}^2} (\mathring{\nabla}^c f) \, \mathring{\nabla}_c \big( \Delta_{\mathbb{S}^2} h +  h \big) \, d\boldsymbol{\Omega}^2 = \int_{\mathbb{S}^2} f \,\Delta_{\mathbb{S}^2} \big( \Delta_{\mathbb{S}^2} h +  h \big) \, d\boldsymbol{\Omega}^2.
\end{equation}

\noindent Altogether, the second order integral \eqref{Integral2nd} therefore simplifies to
\begin{align}
  I_2(f,h) &= -\frac{\theta^2}{2\rho^2} \int_{\mathbb{S}^2} \big( \Delta_{\mathbb{S}^2} f\,\Delta_{\mathbb{S}^2} h - \mathring{\nabla}_a \mathring{\nabla}_c f \, \mathring{\nabla}^a \mathring{\nabla}^c h \big) \, d\boldsymbol{\Omega}^2 \nonumber \\
  &= -\frac{\theta^2}{2\rho^2} \int_{\mathbb{S}^2} \Big( f \,\Delta_{\mathbb{S}^2}^2 h - \big( f \,\Delta_{\mathbb{S}^2}^2 h + f \Delta_{\mathbb{S}^2} h \big) \Big) \, d\boldsymbol{\Omega}^2 \nonumber \\
  &= \frac{\theta^2}{2\rho^2} \int_{\mathbb{S}^2} f \, \Delta_{\mathbb{S}^2} h \, d\boldsymbol{\Omega}^2.
\end{align}

$\qedsymbol$ \\

\newpage
We now proceed to prove Theorem \ref{ThmDeformedScalingLimit}. Recall the formula
\begin{align}
\Lambda_\Theta (f,h) &= \iint \big(f(x) \star_\Theta h(x')\big) \, \Lambda(x,x') \, d\text{vol}_\mathcal{M}(x) \, d\text{vol}_\mathcal{M}(x')
\end{align}

\noindent for the deformed scaling limit two-point function $\Lambda_\Theta$, which we can write explicitly as
\begin{equation}
\begin{aligned}
\Lambda_\Theta (f,h) &= - \frac{r_0^2}{\pi} \lim_{\varepsilon \rightarrow 0_+} \int \frac{f (U,0,\boldsymbol\Omega) \star_\Theta h(U',0,\boldsymbol\Omega')}{(U-U'+i\varepsilon)^2} \, \delta(\boldsymbol\Omega,\boldsymbol\Omega') \, dU dU' d\boldsymbol\Omega^2 d\boldsymbol\Omega'^2 \\
&= - \frac{r_0^2}{\pi} \lim_{\varepsilon \rightarrow 0_+} \int \frac{f (U,0,\boldsymbol\Omega) \star_\Theta h(U',0,\boldsymbol\Omega)}{(U-U'+i\varepsilon)^2} \, dU dU' d\boldsymbol\Omega^2 ,
\end{aligned}
\end{equation}

\noindent where we have used the $\delta$-distribution to eliminate the integral over $\boldsymbol{\Omega}'$. Given that for a spherical deformation, the generalized Rieffel product only acts with respect to $\mathbb{S}^2$, we may thus apply Lemma \ref{LemmaSecondOrderSphereProduct}, which yields that
\begin{equation}
\label{SemiFinalDeformedLambda}
    \Lambda_\Theta (f,h) = - \frac{r_0^2}{\pi} \lim_{\varepsilon \rightarrow 0_+} \int \frac{f\, h + \tfrac{\theta^2}{2\rho^2} f \, \Delta_{\mathbb{S}^2}h}{(U-U'+i\varepsilon)^2} \,dU dU' d\boldsymbol\Omega^2 + \mathcal{O}(\theta^3).
\end{equation}

\noindent Evaluating the individual terms in the integrand, we observe that Expression \eqref{SemiFinalDeformedLambda} decomposes as
\begin{equation}
    \Lambda_\Theta (f,h) = \Lambda(f,h) + \frac{\theta^2}{2\rho^2} \Lambda(f,\Delta_{\mathbb{S}^2}h) + \mathcal{O}(\theta^3),
\end{equation}

\noindent due to the linearity of $\Lambda$, which concludes the proof.

\subsection{Proof of Theorem \ref{DefSympForm}}\label{ProofDefSympForm}
Let us begin with the second-order expansion of the deformed symplectic form \eqref{DeformedSymplecticFormDefinition}, which according to Lemma \ref{LemmaSecondOrderSphereProduct} takes the form
\begin{align}
\sigma_\Theta (f,h) &= r_0^2 \int_{\mathcal{C}_0^\mathrm{in}} \big( (\partial_U f) h + \tfrac{\theta^2}{2\rho^2} (\partial_U f) \Delta_{\mathbb{S}^2} h - (\partial_U h) f - \tfrac{\theta^2}{2\rho^2} (\partial_U h) \Delta_{\mathbb{S}^2} f \big) \, dU d\boldsymbol{\Omega}^2 + \mathcal{O}(\theta^3).
\end{align}

\noindent Rearranging the terms yields that
\begin{align}
\sigma_\Theta (f,h) &= r_0^2 \int_{\mathcal{C}_0^\mathrm{in}} \Big( (\partial_U f) h - (\partial_U h) f + \tfrac{\theta^2}{2\rho^2} \big( (\partial_U f) \Delta_{\mathbb{S}^2} h  - (\partial_U h) \Delta_{\mathbb{S}^2} f \big) \Big) \, dU d\boldsymbol{\Omega}^2 + \mathcal{O}(\theta^3) \nonumber \\
&= \sigma(f,h) + \tfrac{\theta^2 r_0^2}{2\rho^2} \int_{\mathcal{C}_0^\mathrm{in}}  \big( (\partial_U f) \Delta_{\mathbb{S}^2} h  - (\partial_U h) \Delta_{\mathbb{S}^2} f \big) \, dU d\boldsymbol{\Omega}^2 + \mathcal{O}(\theta^3) \nonumber \\
&= \sigma(f,h) + \tfrac{\theta^2 r_0^2}{2\rho^2} \int_{\mathcal{C}_0^\mathrm{in}}  \big( (\partial_U f) \Delta_{\mathbb{S}^2} h  - (\partial_U \Delta_{\mathbb{S}^2} h) f \big) \, dU d\boldsymbol{\Omega}^2 \nonumber + \mathcal{O}(\theta^3) \\
&= \sigma(f,h) + \tfrac{\theta^2}{2\rho^2} \, \sigma(f, \Delta_{\mathbb{S}^2} h) + \mathcal{O}(\theta^3),
\end{align}

\noindent where in the final step we have used that $\Delta_{\mathbb{S}^2}$ is symmetric on $C^\infty(\mathbb{S}^2)\subset L^2(\mathbb{S}^2,d\boldsymbol{\Omega}^2)$, i.e.\ $\int_{\mathbb{S}^2} f \,\Delta_{\mathbb{S}^2} h \,d\boldsymbol{\Omega}^2 = \int_{\mathbb{S}^2} h \,\Delta_{\mathbb{S}^2} f \,d\boldsymbol{\Omega}^2$ for all $f,h\in C^\infty(\mathbb{S}^2)$, which can be easily proven by integrating by parts, using similar arguments as in Appendix~\ref{ProofSphDef}. \\

In particular, recalling that the undeformed symplectic form constitutes (twice) the imaginary part of the undeformed two-point function $\Lambda$, i.e. $\sigma(f,h) = 2\,\mathrm{Im}\Lambda (f,h)$, it follows that 
\begin{equation}
    \begin{aligned}
        \sigma_\Theta (f,h) &= \sigma(f,h) + \tfrac{\theta^2}{2\rho^2} \, \sigma(f, \Delta_{\mathbb{S}^2} h) + \mathcal{O}(\theta^3) \\
        &= 2\,\mathrm{Im}\big( \Lambda (f,h) \big) + \tfrac{\theta^2}{\rho^2} \mathrm{Im}\big( \Lambda (f, \Delta_{\mathbb{S}^2} h) \big) + \mathcal{O}(\theta^3),
    \end{aligned}
\end{equation}

\noindent up to second order in $\theta$. Using the $\mathbb{R}$-linearity of the imaginary part, we therefore obtain
\begin{equation}
\sigma_\Theta (f,h) = 2\,\mathrm{Im}\Big( \Lambda(f,h) + \tfrac{\theta^2}{2\rho^2} \Lambda (f, \Delta_{\mathbb{S}^2} h) \Big) + \mathcal{O}(\theta^3) = 2\,\mathrm{Im}\big( \Lambda_\Theta(f,h) \big) + \mathcal{O}(\theta^3).
\end{equation}

To prove antisymmetry of $\sigma_\Theta$, let us consider
\begin{equation}
\sigma_\Theta (h,f) = \sigma(h,f) + \tfrac{\theta^2}{2\rho^2} \sigma (h,\Delta_{\mathbb{S}^2} f) + \mathcal{O}(\theta^3).
\end{equation}

\noindent While the first term $\sigma(h,f)$ is antisymmetric by definition (cf. \cite{KPV:2021ea}), the second term computes to
\begin{equation}
\sigma (h,\Delta_{\mathbb{S}^2} f) = r_0^2 \int_{\mathcal{C}_0^\mathrm{in}}  \big( (\partial_U h) \Delta_{\mathbb{S}^2} f  - (\partial_U \Delta_{\mathbb{S}^2} f) h \big) \, dU d\boldsymbol{\Omega}^2.
\end{equation}

\noindent Here, we can use the symmetry of $\Delta_{\mathbb{S}^2}$ on $C^\infty(\mathbb{S}^2)\subset L^2(\mathbb{S}^2,d\boldsymbol{\Omega}^2)$ again, in order to write
\begin{equation}
\sigma (h,\Delta_{\mathbb{S}^2} f) = r_0^2 \int_{\mathcal{C}_0^\mathrm{in}}  \big( (\partial_U \Delta_{\mathbb{S}^2} h) \, f  - (\partial_U  f)\Delta_{\mathbb{S}^2} h \big) \, dU d\boldsymbol{\Omega}^2 = -\sigma(f,\Delta_{\mathbb{S}^2} h).
\end{equation}

\noindent Altogether, we obtain that
\begin{equation}
\sigma_\Theta (h,f) = -\sigma(f,h) - \tfrac{\theta^2}{2\rho^2} \sigma(f,\Delta_{\mathbb{S}^2} h) + \mathcal{O}(\theta^3) = -\sigma_\Theta(f,h) + \mathcal{O}(\theta^3),
\end{equation}

\noindent which proves the antisymmetry of $\sigma_\Theta$, up to second order in $\theta$. \\

Lastly, we need to verify that $\sigma_\Theta$ is also nondegenerate and bilinear up to second order in $\theta$. Analogously to \cite{DMV:2026axdef}, the nondegeneracy of $\sigma_\Theta$ on $C_0^\infty(\mathcal{C}_0^\mathrm{in})/\mathrm{ker}(\sigma_\Theta)$ is fulfilled by definition, since the kernel
\begin{equation}
\mathrm{ker}(\sigma_\Theta) = \{ f\in C_0^\infty(\mathcal{C}_0^\mathrm{in}) \; \vert \; \sigma_\Theta(f,g) = 0 \quad \forall \;g\in C_0^\infty(\mathcal{C}_0^\mathrm{in}) \}
\end{equation}

\noindent is already removed from its domain. Bilinearity of $\sigma_\Theta$ follows from the bilinearity of the undeformed symplectic form $\sigma$, together with the linearity of $\Delta_{\mathbb{S}^2}$.

\subsection{Proof of Lemma \ref{LemmaExpandedLambdaTheta}}\label{ProofExpandedLambdaTheta}
Given the expansions
\begin{align}
\label{fModeExpansion}
    f (U, \boldsymbol{\Omega}) &= \sum_{l=0}^\infty \sum_{m=-l}^l f_{lm}(U) \, Y_{lm}(\boldsymbol{\Omega}) \\
    h (U, \boldsymbol{\Omega}) &= \sum_{l=0}^\infty \sum_{m=-l}^l h_{lm}(U) \, Y_{lm}(\boldsymbol{\Omega}),
    \label{hModeExpansion}
\end{align}

\noindent for $f,h\in C_0^\infty(\mathcal{C}_0^\mathrm{in})$, the undeformed two-point function $\Lambda(f,h)$ can be written as
\begin{align}
\label{ExpandedLambdaStep1}
\Lambda (f,h) = \sum_{l=0}^\infty \sum_{l'=0}^\infty \sum_{m=-l}^l \sum_{m'=-l'}^{l'} \chi_\Lambda(f_{lm},h_{l'm'}) \iint Y_{lm}(\boldsymbol{\Omega}) \, Y_{l'm'}(\boldsymbol{\Omega}') \, \delta (\boldsymbol{\Omega},\boldsymbol{\Omega}') \, d\boldsymbol{\Omega}^2 d\boldsymbol{\Omega}'^2,
\end{align}

\noindent where we have used that the mode expansions \eqref{fModeExpansion} and \eqref{hModeExpansion} converge absolutely and uniformly \cite{CD:1953mp}, and that $\vert \chi_\Lambda(f_{lm},h_{l'm'}) \vert < \infty$ for $f_{lm},h_{l'm'}\in C_0^\infty(\mathbb{R})$, to interchange the order of summation and integration. Applying the $\delta$-distribution and using the orthogonality relation
\begin{equation}
\int Y_{lm}(\boldsymbol{\Omega}) \, Y_{l'm'}(\boldsymbol{\Omega}) \, d\boldsymbol{\Omega}^2 = \delta_{ll'} \, \delta_{mm'}\;,
\end{equation}

\noindent the expansion \eqref{ExpandedLambdaStep1} simplifies to
\begin{align}
\label{ExpandedLambdaStep2}
\Lambda (f,h) = \sum_{l=0}^\infty \sum_{m=-l}^l\chi_\Lambda(f_{lm},h_{lm}).
\end{align}

Similarly, the second-order deformed two-point function
\begin{equation}
    \Lambda_\Theta (f,h) = \Lambda \Big(f,\big( 1 + \tfrac{\theta^2} {2\rho^2} \Delta_{\mathbb{S}^2}\big)h\Big)
\end{equation}

\noindent can be expanded as
\begin{align}
\label{ExpandedLambdaThetaStep1}
\Lambda_\Theta (f,h) = \sum_{l,m} \sum_{l',m'}\chi_\Lambda(f_{lm},h_{l'm'}) \int Y_{lm}(\boldsymbol{\Omega}) \big( 1 + \tfrac{\theta^2} {2\rho^2} \Delta_{\mathbb{S}^2}\big) Y_{l'm'}(\boldsymbol{\Omega}) \, d\boldsymbol{\Omega}^2.
\end{align}

\noindent Given that
\begin{equation}
\Delta_{\mathbb{S}^2}\, Y_{l'm'}(\boldsymbol{\Omega}) = -l'(l'+1) \, Y_{l'm'}(\boldsymbol{\Omega})
\end{equation}

\noindent and using the same steps as before, we may rewrite Expression \eqref{ExpandedLambdaThetaStep1} as
\begin{equation}
\Lambda_\Theta (f,h) = \sum_{l,m} \big( 1 - \tfrac{\theta^2} {2\rho^2} l(l+1)\big)\,\chi_\Lambda(f_{lm},h_{lm}),
\end{equation}

\noindent thereby concluding the proof.

\subsection{Proof of Theorem \ref{TheoremDeformedState}}\label{ProofDeformedState}
Recall that the second-order expansion of the spherically deformed two-point function $\Lambda_\Theta$ can be decomposed into a symmetric part $\mu_{\Lambda_\Theta}$ and the antisymmetric symplectic form $\sigma_\Theta$, i.e.
\begin{equation}
    \Lambda_\Theta (f,h) = \mu_{\Lambda_\Theta} (f,h) + \frac{i}{2}\sigma_\Theta(f,h),
\end{equation}

\noindent which is consistent with the result of Theorem \ref{DefSympForm}, namely that $\sigma_\Theta = 2\mathrm{Im}(\Lambda_\Theta)$. Moreover, applying the arguments of Lemma \ref{LemmaExpandedLambdaTheta} to the deformed symplectic form, we may expand $\sigma_\Theta$ for $f,h\in\Gamma_{L(\theta)}$ as
\begin{equation}
\sigma_\Theta (f,h) = \sum_{l=0}^L \sum_{m=-l}^l P_l(\theta) \, \sigma_0 (f_{lm},h_{lm}),
\end{equation}

\noindent where $\sigma_0$ denotes the $U$-dependent part of the undeformed symplectic form $\sigma$, i.e.
\begin{equation}
\sigma_0 (\mathfrak{f},\mathfrak{h}) = r_0^2 \int_\mathbb{R} \big( (\partial_U \mathfrak{f}) \, \mathfrak{h} - (\partial_U \mathfrak{h}) \, \mathfrak{f} \big)\, dU
\end{equation}

\noindent for $\mathfrak{f},\mathfrak{h} \in C_0^\infty(\mathbb{R})$. \\

In order to prove that
\begin{equation}
\omega_{\Lambda_\Theta} \big( W_\Theta(f) \big) = e^{-\tfrac{1}{2}\Lambda_\Theta(f,f)}
\end{equation}

\noindent indeed defines an algebraic state on the Weyl algebra $\mathscr{W}_\Theta = \mathscr{W}[\Gamma_{L(\theta)}]$, we therefore need to prove that the symmetric part $\mu_{\Lambda_\Theta}(f,f) = \Lambda_\Theta(f,f)$ dominates the symplectic form (cf. \cite{Verch:1997pur}) according to Inequality \eqref{DominatingInequality}, i.e.
\begin{equation}
\label{DominatingInequalityAppendix}
\vert \sigma_\Theta (f,h) \vert^2 \leq 4\,\Lambda_\Theta (f,f) \, \Lambda_\Theta(h,h),
\end{equation}

\noindent for all $f,h \in \Gamma_{L(\theta)}$. Thus, we compute
\begin{equation}
\label{InequalityProofStep1}
\vert \sigma_\Theta (f,h) \vert = \left\vert \sum_{l,m} P_l (\theta) \, \sigma_0 (f_{lm},h_{lm}) \right\vert \leq \sum_{l,m} P_l (\theta) \left\vert \sigma_0 (f_{lm},h_{lm}) \right\vert \, ,
\end{equation}

\noindent where we have used that $P_l(\theta) > 0$ for all $l\leq L$. Next, we recall that the undeformed two-point function $\Lambda$ fulfills Inequality \eqref{DominatingInequality} with respect to the undeformed symplectic form $\sigma$ (cf. \cite{KPV:2021ea}), i.e.
\begin{equation}
\vert \sigma (f,h) \vert^2 \leq 4\,\Lambda (f,f) \, \Lambda(h,h),
\end{equation}

\noindent which also holds mode-wise\footnote{The easiest way to see this is to consider test functions $f,h\in\Gamma_{L(\theta)}$ that only possess one single nonvanishing angular mode $(j,k)$, i.e. $f=f_{jk}Y_{jk}$ and $h=h_{jk}Y_{jk}$. In this case, $\Lambda(f,f) = \chi_\Lambda(f_{jk},f_{jk})$, and similarly $\sigma(f,h)=\sigma_0(f_{jk},h_{jk})$, and consequently $\vert \sigma_0 (f_{jk},h_{jk}) \vert^2 \leq 4\, \chi_\Lambda(f_{jk},f_{jk}) \, \chi_\Lambda(h_{jk},h_{jk})$ for all $f_{jk},h_{jk}\in C_0^\infty(\mathbb{R})$.}, i.e.
\begin{equation}
\vert \sigma_0 (f_{lm},h_{lm}) \vert^2 \leq 4\, \chi_\Lambda(f_{lm},f_{lm}) \, \chi_\Lambda(h_{lm},h_{lm}).
\end{equation}

\noindent Inserting this result into Inequality \eqref{InequalityProofStep1}, we obtain
\begin{equation}
\vert \sigma_\Theta (f,h) \vert \leq 2\, \sum_{l,m} P_l (\theta) \sqrt{\chi_\Lambda(f_{lm},f_{lm})} \sqrt{\chi_\Lambda(h_{lm},h_{lm})},
\end{equation}

\noindent which, using the positivity of $P_l(\theta)$, can be rewritten as
\begin{equation}
   \vert \sigma_\Theta (f,h) \vert \leq 2\, \sum_{l,m} \sqrt{P_l (\theta)\,\chi_\Lambda(f_{lm},f_{lm})} \sqrt{P_l (\theta)\,\chi_\Lambda(h_{lm},h_{lm})}.
\end{equation}

\noindent Applying the Cauchy-Schwarz inequality to the finite sums over the retained angular momentum sectors, we obtain
\begin{equation}
    \vert \sigma_\Theta (f,h) \vert \leq 2 \left( \sum_{l,m} P_l(\theta) \, \chi_\Lambda(f_{lm},f_{lm}) \right)^\frac{1}{2} \left( \sum_{l,m} P_l(\theta) \, \chi_\Lambda(h_{lm},h_{lm}) \right)^\frac{1}{2}.
\end{equation}

\noindent Finally, using Lemma \ref{LemmaExpandedLambdaTheta}, we can identify the two sums with $\Lambda_\Theta(f,f)$ and $\Lambda_\Theta(h,h)$, respectively, which confirms that Inequality \eqref{DominatingInequalityAppendix} is fulfilled for all $f,h\in\Gamma_{L(\theta)}$.

\subsection{Proof of Proposition \ref{PropDefRelEnt}}\label{ProofDefRelEnt}
Let us begin with Formula \eqref{DefRelEntFormula}, i.e.
\begin{align}
S^\text{rel}(\omega_{\Lambda_\Theta} \vert \omega_f^\Theta) &= i \left.\frac{d}{dt}\right\vert_{t=0} \omega_{\Lambda_\Theta} \left( {W}_\Theta(-f) {W}_\Theta(f^t) \right),
\end{align}

\noindent Using the Weyl relations for $\mathscr{W}_\Theta$ and the deformed symplectic form $\sigma_\Theta$, we obtain
\begin{align}
S^\text{rel}(\omega_{\Lambda_\Theta} \vert \omega_f^\Theta) &= i \left.\frac{d}{dt}\right\vert_{t=0} e^{\frac{i}{2} \sigma_\Theta(f,f^t)} e^{- \frac{1}{2}\Lambda_\Theta(f^t-f, f^t-f)} \\
&= i \left.\frac{d}{dt}\right\vert_{t=0} e^{\frac{1}{2}\left( i\sigma_\Theta(f,f^t) - \Lambda_\Theta(f^t-f, f^t-f) \right)} \nonumber \\
&= i \left[ e^{\frac{1}{2}\left( i\sigma_\Theta(f,f^t) - \Lambda_\Theta(f^t-f, f^t-f) \right)} \frac{d}{dt} \left( \frac{1}{2} \left( i\sigma_\Theta(f,f^t) - \Lambda_\Theta(f^t-f,f^t-f) \right) \right) \right]_{t=0}, \nonumber
\end{align}

\noindent by the same arguments as in the undeformed case, see \cite{KPV:2021ea}. Furthermore, we recall that $\left.f^t (U,\boldsymbol\Omega) \right\vert_{t=0} = f$ for all $f\in \Gamma_{L(\theta)}$, which yields that
\begin{equation}
\left.\frac{d}{dt}\right\vert_{t=0} \Lambda_\Theta (f^t-f,f^t-f) = \left[ \Lambda_\Theta\left(\frac{d}{dt}(f^t-f), f^t-f\right) + \Lambda_\Theta\left( f^t-f, \frac{d}{dt}(f^t-f) \right) \right]_{t=0} = 0.
\end{equation}

\noindent Given that also $\sigma_\Theta(f,f) = 0$ by antisymmetry, we consequently arrive at the formula
\begin{equation}
\label{FormulaDRE}
S^\text{rel}(\omega_{\Lambda_\Theta} | \omega_{f}^\Theta) = -\frac{1}{2} \left. \frac{d}{dt} \right\vert_{t=0} \sigma_\Theta (f,f^t).
\end{equation}

\noindent Hence, the relative entropy between coherent excitations in the spherically deformed theory depends exclusively on the deformed symplectic form $\sigma_\Theta$. To explicitly evaluate equation \eqref{FormulaDRE}, we take the second-order formula established in Theorem \ref{DefSympForm}, from which we obtain
\begin{align}
S^\text{rel}(\omega_{\Lambda_\Theta} | \omega_f^\Theta) &= \frac{1}{2} \left. \frac{d}{dt} \right\vert_{t=0} \sigma_\Theta (f^t,f) \nonumber \\
&=  \frac{1}{2} \left. \frac{d}{dt} \right\vert_{t=0} \left( \sigma(f^t,f) + \tfrac{\theta^2}{2\rho^2} \, \sigma(f^t, \Delta_{\mathbb{S}^2} f) \right) \nonumber \\
&= S^\text{rel}(\omega_\Lambda | \omega_f) + \frac{\theta^2}{4\rho^2} \left. \frac{d}{dt} \right\vert_{t=0} \sigma(f^t, \Delta_{\mathbb{S}^2} f)
\end{align}

\noindent Let us now evaluate the quadratic term in $\theta$ explicitly, i.e.
\begin{align}
\frac{\theta^2}{4\rho^2} \left. \frac{d}{dt} \right\vert_{t=0} \sigma(f^t, \Delta_{\mathbb{S}^2} f) &= \frac{\theta^2 r_0^2}{4\rho^2} \left. \frac{d}{dt} \right\vert_{t=0} \int_{\mathcal{C}_0^\mathrm{in}} \big( (\partial_U f^t) \, \Delta_{\mathbb{S}^2} f-(\partial_U \Delta_{\mathbb{S}^2} f) f^t \big) \,dU d\boldsymbol{\Omega}^2 \nonumber \\
&= \frac{\pi\theta^2 r_0^2}{2\rho^2} \int_{\mathcal{C}_0^\mathrm{in}} \Big( \big( \partial_U f + U (\partial_U^2f) \big) \Delta_{\mathbb{S}^2}f - (\partial_U \Delta_{\mathbb{S}^2} f) \, U (\partial_U f) \Big)\, dU d\boldsymbol{\Omega}^2,
\label{SecondOrderRelativeEntropyStep1}
\end{align}

\noindent where we have used that $f\in \Gamma_{L(\theta)} \subset C_0^\infty(\mathcal{C}_0^\mathrm{in})$, together with the identity
\begin{equation}
\left. \frac{d}{dt} \right\vert_{t=0} f^t(U,\boldsymbol\Omega) = \left. \frac{d}{dt} \right\vert_{t=0} f(e^{2\pi t} U,\boldsymbol\Omega) = 2\pi U \partial_U f(U,\boldsymbol\Omega).
\end{equation}

\noindent Integrating by parts, we observe that
\begin{equation}
\int_\mathbb{R} U (\partial_U^2 f) \Delta_{\mathbb{S}^2}f \,dU = - \int_\mathbb{R} \big( (\partial_Uf) \Delta_{\mathbb{S}^2}f + U (\partial_U f)  \Delta_{\mathbb{S}^2} (\partial_U f) \big)\, dU,
\end{equation}

\noindent so that Expression \eqref{SecondOrderRelativeEntropyStep1} simplifies to
\begin{equation}
\frac{\theta^2}{4\rho^2} \left. \frac{d}{dt} \right\vert_{t=0} \sigma(f^t, \Delta_{\mathbb{S}^2} f) = -\frac{\pi \theta^2r_0^2}{\rho^2} \int_{\mathcal{C}_0^{\mathrm{in}}} U (\partial_U f) \Delta_{\mathbb{S}^2} (\partial_U f)\, dU d\boldsymbol{\Omega}^2.
\end{equation}

\noindent Explicitly, the relative entropy $S^\text{rel}(\omega_{\Lambda_\Theta} \vert \omega_f^\Theta)$ therefore computes as
\begin{equation}
S^\text{rel}(\omega_{\Lambda_\Theta} \vert \omega_f^\Theta) = S^\text{rel}(\omega_{\Lambda} \vert \omega_f) -\frac{\pi \theta^2r_0^2}{\rho^2} \int_{\mathcal{C}_0^{\mathrm{in}}} U (\partial_U f) \Delta_{\mathbb{S}^2} (\partial_U f)\, dU d\boldsymbol{\Omega}^2,
\end{equation}

\noindent up to second order in the deformation parameter $\theta$.

\newpage
{\footnotesize
\bibliographystyle{unsrt}
\bibliography{bibliography}}

@article{Hollands:2020relent,
    author = {Hollands, S.},
    title = {Relative entropy for coherent states in chiral {CFT}},
    doi = {10.1007/s11005-019-01238-z},
    journal = {Lett. Math. Phys.},
    volume = {110},
    pages = {713--733},
    year = {2020},
}

@article{Uhlmann:1977relent,
    author = {Uhlmann, A.},
    title = {Relative entropy and the {W}igner-{Y}anase-{D}yson-{L}ieb concavity in an interpolation theory},
    doi = {10.1007/BF01609834},
    journal = {Commun. Math. Phys.},
    volume = {54},
    pages = {21--32},
    year = {1977},
}

@article{Madore:1992fs,
    author  = {Madore, J.},
    title   = {The Fuzzy Sphere},
    journal = {Class. Quantum Grav.},
    volume  = {9},
    year    = {1992},
    pages   = {69--88},
    doi = {10.1088/0264-9381/9/1/008},
 }

@misc{Perez:2004lqg,
  author        = {Perez, A.},
  title         = {Introduction to Loop Quantum Gravity and Spin Foams},
  year          = {2004},
  eprint        = {gr-qc/0409061},
  archivePrefix = {arXiv},
  note          = {Proceedings of the II International Conference on
                   Fundamental Interactions, Pedra Azul, Brazil, June 2004}
}

@article{Dolan:2005qbh,
    author  = {Dolan, B. P.},
    title   = {Quantum black holes: {T}he event horizon as a fuzzy sphere},
    journal = {JHEP},
    volume  = {2005},
    year    = {2005},
    number  = {02},
    pages = {008},
    doi = {10.1088/1126-6708/2005/02/008},
 }

@article{KSG:2014ent,
    author  = {Karczmarek, J. L. and Sabella-Garnier, P.},
    title   = {Entanglement entropy on the fuzzy sphere},
    journal = {JHEP},
    volume  = {2014},
    year    = {2014},
    number  = {129},
    doi = {10.1007/JHEP03(2014)129},
 }

@article{Silva:2008fsbh,
    author  = {Silva, C. A. S.},
    title   = {Fuzzy spaces topology change as a possible solution to the black hole information loss paradox},
    journal = {Phys. Lett. B},
    volume  = {677},
    year    = {2009},
    pages   = {318--321},
    doi = {10.1016/j.physletb.2009.05.031},
 }

@article{GKP:1996ncqft,
   author  = {Grosse, H. and Klim\v{c}ík, C. and Pre\v{s}najder, P.},
    title   = {Finite quantum field theory in noncommutative geometry},
    journal = {Int. J. Theor. Phys.},
    volume  = {35},
    year    = {1996},
    pages   = {231--244},
    doi = {10.1007/BF02083810},
 }

@article{GP:1993ncm,
    author  = {Grosse, H. and Pre\v{s}najder, P.},
    title   = {The construction of noncommutative manifolds using coherent states},
    journal = {Lett. Math. Phys.},
    volume  = {28},
    year    = {1993},
    pages   = {239--250},
    doi = {10.1007/BF00745155},
 }

@article{Rieffel:1993defq,
    author  = {Rieffel, M. A.},
    title   = {Deformation Quantization for Actions of $\mathbf{R}^d$},
    journal = {Memoirs of the American Mathematical Society},
    year    = {1993},
    volume  = {106},
    number  = {506},
    publisher = {American Mathematical Society},
 }

@incollection{BS:2008wcn,
    author  = {Buchholz, D. and Summers, S. J.},
    title   = {Warped Convolutions: {A} Novel Tool in the Construction of Quantum Field Theories},
    booktitle = {Quantum Field Theory and Beyond},
    editor = {Seiler, E. and Sibold, K.},
    year    = {2008},
    pages = {107--121},
    doi = {10.1142/9789812833556_0007},
    publisher   = {World Scientific},
 }

@incollection{LS:2016defkms,
    author  = {Lechner, G. and Schlemmer, J.},
    title   = {Thermal Equilibrium States for Quantum Fields on Non-commutative Spacetimes},
    editor = {Finster, F. and Kleiner, J. and R{\"o}ken, C. and Tolksdorf, J.},
    booktitle = {Quantum Mathematical Physics: {A} Bridge between Mathematics and Physics},
    year    = {2016},
    publisher   = {Birkhäuser},
    doi = {10.1007/978-3-319-26902-3_10},
    pages = {179--199},
 }

@article{BLS:2011wcrd,
    author  = {Buchholz, D. and Lechner, G. and Summers, S. J.},
    title   = {Warped Convolutions, {R}ieffel Deformations and the Construction of Quantum Field Theories},
    journal = {Commun. Math. Phys.},
    volume  = {304},
    year    = {2011},
    pages   = {95--123},
    doi = {10.1007/s00220-010-1137-1},
 }

@article{KPV:2021ea,
    author  = {Kurpicz, F. and Pinamonti, N. and Verch, R.},
    title   = {Temperature and entropy-area relation of quantum matter near spherically symmetric outer trapping horizons},
    journal = {Lett. Math. Phys.},
    volume  = {111},
    year    = {2021},
    number  = {110},
    doi = {10.1007/s11005-021-01445-7},
 }

@article{DFR:1995ncs,
    author  = {Doplicher, S. and Fredenhagen, K. and Roberts, J. E.},
    title   = {The quantum structure of spacetime at the {P}lanck scale and quantum fields},
    journal = {Commun. Math. Phys.},
    volume  = {172},
    year    = {1995},
    pages   = {187--220},
    doi = {10.1007/BF02104515},
 }

@incollection{BDMP:2015qst,
    author  = {Bahns, D. and Doplicher, S. and Morsella, G. and Piacitelli, G.},
    title   = {Quantum Spacetime and Algebraic Quantum Field Theory},
    booktitle = {Advances in Algebraic Quantum Field Theory},
    editor = {Brunetti, R. and Dappiaggi, C. and Fredenhagen, K. and Yngvason, J.},
    pages = {289--329},
    year    = {2015},
    publisher = {Springer},
    doi = {10.1007/978-3-319-21353-8_7},
 }

@article{BW:2007lncs,
author = {Bahns, D. and Waldmann, S.},
title = {Locally Noncommutative Space-times},
journal = {Rev. Math. Phys.},
volume = {19},
number = {03},
pages = {273--305},
year = {2007},
doi = {10.1142/S0129055X0700295X},
}

@book{Wald:1984gr,
  author    = {Wald, R. M.},
  year      = {1984},
  title     = {General Relativity},
  publisher = {The University of Chicago Press},
  edition   = {},
}

@book{CD:1953mp,
  author    = {Courant, R. and Hilbert, D.},
  title     = {Methods of Mathematical Physics},
  volume    = {1},
  publisher = {Interscience Publishers},
  address   = {New York},
  year      = {1953}
}

@article{HL:2025qnec,
    author = {Hollands, S. and Longo, R.},
    title = {A New Proof of the {QNEC}},
    doi = {10.1007/s00220-025-05450-y},
    journal = {Commun. Math. Phys.},
    volume = {406},
    pages = {269},
    year = {2025},
}

@article{Nicolini:2009qbh,
    author  = {Nicolini, P.},
    title   = {Noncommutative Black Holes, The Final Appeal To Quantum Gravity: {A} Review},
    journal = {Int. J. Mod. Phys. A},
    volume  = {24},
    year    = {2009},
    pages   = {1229--1308},
    doi = {10.1142/S0217751X09043353},
 }

@article{Much:2021mdga,
    author  = {Much, A.},
    title   = {A deformation quantization for non-flat spacetimes and applications to {QFT}},
    journal = {J. Phys. A: Math. Theor.},
    year    = {2024},
    volume  = {57},
    pages = {295306},
    doi = {10.1088/1751-8121/ad5b2f},
 }

@article{Much:2025genrd,
title = {Quantum spacetimes from general relativity?},
journal = {J. Geom. Phys.},
volume = {209},
pages = {105370},
year = {2025},
doi = {10.1016/j.geomphys.2024.105370},
author = {Much, A.},
}

@article{Mueck:2001group,
title = {Ideas on the semi-Classical Path Integral over Embedded Manifolds},
journal = {Fortschr. Phys.},
volume = {49},
pages = {607--615},
year = {2001},
doi = {10.1002/1521-3978(200105)49:4/6<607::AID-PROP607>3.0.CO;2-I},
author = {Mück, W.},
}

@article{Kontsevich:2003defq,
title = {Deformation Quantization of {P}oisson Manifolds},
journal = {Lett. Math. Phys.},
volume = {66},
pages = {157--216},
year = {2003},
doi = {10.1023/B:MATH.0000027508.00421.bf},
author = {Kontsevich, M.},
}

@article{FM:2020defds,
    author  = {Fr\"ob, M. B. and Much, A.},
    title   = {Strict deformations of quantum field theory in de {S}itter spacetime},
    journal = {J. Math. Phys.},
    volume  = {62},
    year    = {2021},
    pages  = {062302},
    doi = {10.1063/5.0046666},
 }

@article{FL:2023fbh,
    author  = {Finster, F. and Lottner, M.},
    title   = {The Fermionic Entanglement Entropy of the Vacuum State of a {S}chwarzschild Black Hole Horizon},
    journal = {Ann. Henri Poincaré},
    year    = {2025},
    volume = {26},
    pages = {527--595},
    doi  = {10.1007/s00023-024-01459-6},
 }

@article{GL:2007fields,
year = {2007},
volume = {2007},
number = {11},
pages = {012},
author = {Grosse, H. and Lechner, G.},
title = {Wedge-local quantum fields and noncommutative {M}inkowski space},
journal = {JHEP},
doi = {10.1088/1126-6708/2007/11/012},
}

@book{Lee:2012mfld,
  author    = {Lee, J. M.},
  year      = {2012},
  title     = {Introduction to Smooth Manifolds},
  series = {Graduate Texts in Mathematics},
  publisher = {Springer},
  doi = {10.1007/978-1-4419-9982-5},
}

@article{FW:2007dqft,
    author  = {Fiore, G. and Wess, J.},
    title   = {Full twisted {P}oincaré symmetry and quantum field theory on {M}oyal-{W}eyl spaces},
    journal = {Phys. Rev. D},
    volume  = {75},
    year    = {2007},
    pages   = {105022},
    doi = {10.1103/PhysRevD.75.105022}
 }

@incollection{KM:2015aqft,
    author  = {Khavkine, I. and Moretti, V.},
    title   = {Algebraic {QFT} in Curved Spacetime and quasifree Hadamard states: {A}n introduction.},
    booktitle = {Advances in Algebraic Quantum Field Theory},
    editor = {Brunetti, R. and Dappiaggi, C. and Fredenhagen, K. and Yngvason, J.},
    year    = {2015},
    publisher = {Springer},
    doi = {10.1007/978-3-319-21353-8_5},
    pages = {191--251},
 }

@incollection{FR:2019aqft,
    author  = {Fewster, C. J. and Rejzner, K.},
    title   = {Algebraic Quantum Field Theory -- an introduction},
    year    = {2020},
    booktitle = {Progress and Visions in Quantum Theory in View of Gravity: {B}ridging Foundations of Physics and Mathematics},
    pages = {1-61},
    editor = {Finster, F. and Giulini, D. and Kleiner, J. and Tolksdorf, J.},
    doi = {10.1007/978-3-030-38941-3_1},
    publisher = {Birkh\"auser},
 }

@article{Araki:1976relent,
    author  = {Araki, H.},
    title   = {Relative Entropy of States of von {N}eumann Algebras},
    journal = {Publ. RIMS, Kyoto Univ.},
    volume  = {11},
    year    = {1976},
    pages   = {809--833},
    doi = {10.2977/PRIMS/1195191148},
 }

@article{Borchers:2000modth,
    author  = {Borchers, H. J.},
    title   = {On revolutionizing quantum field theory with {T}omita’s modular theory},
    journal = {J. Math. Phys.},
    volume  = {41},
    year    = {2000},
    pages   = {3604--3673},
    doi = {10.1063/1.533323},
 }

@incollection{Summers:2006modth,
    author  = {Summers, S. J.},
    title   = {Tomita–{T}akesaki Modular Theory},
    booktitle = {Encyclopedia of Mathematical Physics},
    editor = {Françoise, J.-P. and Naber, G. L. and Tsou, S. T.},
    year    = {2006},
    publisher = {Academic Press},
    pages = {251--257}
 }

@article{Longo:2019relent,
    author  = {Longo, R.},
    title   = {Entropy of coherent excitations},
    journal = {Lett. Math. Phys.},
    volume  = {109},
    year    = {2019},
    pages   = {2587--2600},
    doi = {10.1007/s11005-019-01196-6},
 }

@article{Casini:2008rebb,
    author  = {Casini, H.},
    title   = {Relative entropy and the {B}ekenstein bound},
    journal = {Class. Quantum Grav.},
    volume  = {25},
    year    = {2008},
    pages   = {205021},
    doi = {10.1088/0264-9381/25/20/205021},
 }

@article{DMV:2026axdef,
    author  = {Dorau, P. and Much, A. and Verch, R.},
    title   = {Noncommutative {QFT} and Relative Entropy on Axisymmetric Bifurcate {K}illing Horizons},
    journal = {arXiv e-print},
    year    = {2026},
    number  = {arXiv:2603.13029},
 }

@article{DMSV:2026rt,
    author  = {Dorau, P. and Much, A. and Sangaletti, L. and Verch, R.},
    title   = {A {UV}-Finite Refinement of the {Ryu-Takayanagi} Relation in {AdS$_3$/CFT$_2$}},
    journal = {arXiv e-print},
    year    = {2026},
    number  = {arXiv:2606.27915},
 }

@article{SheikhJabbari:2006fuzz,
title = {Inherent holography in fuzzy spaces and an {N}-tropic approach to the cosmological constant problem},
journal = {Phys. Lett. B},
volume = {642},
pages = {119--123},
year = {2006},
doi = {10.1016/j.physletb.2006.08.083},
author = {Sheikh-Jabbari, M. M.},
}

@article{HLSJ:2002fuzz,
  title = {Coherent state induced star product on ${R}_{\ensuremath{\lambda}}^{3}$ and the fuzzy sphere},
  author = {Hammou, A. B. and Lagraa, M. and Sheikh-Jabbari, M. M.},
  journal = {Phys. Rev. D},
  volume = {66},
  issue = {2},
  pages = {025025},
  year = {2002},
  doi = {10.1103/PhysRevD.66.025025},
}

@article{ABCK:1998qgbh,
   title={Quantum Geometry and Black Hole Entropy},
   volume={80},
   DOI={10.1103/physrevlett.80.904},
   number={5},
   journal={Phys. Rev. Lett.},
   author={Ashtekar, A. and Baez, J. and Corichi, A. and Krasnov, K.},
   year={1998},
   pages={904–907},
}

@article{DFGMMP:2024dS,
    author = {D’Angelo, E. and Fröb, M. B. and Galanda, S. and Meda, P. and Much, A. and Papadopoulos, K.},
    title = {Entropy-Area Law and Temperature of de {S}itter Horizons from Modular Theory},
    journal = {Prog. Theor. Exp. Phys.},
    volume = {2024},
    issue = {2},
    pages = {021A01},
    year = {2024},
    doi = {10.1093/ptep/ptae003},
}

@article{Moyal:1949prod, 
  title={Quantum mechanics as a statistical theory},
  volume={45},
  doi={10.1017/S0305004100000487}, 
  number={1},
  journal={Math. Proc. Camb. Philos. Soc.}, 
  author={Moyal, J. E.}, 
  year={1949},
  pages={99–124},
}

@article{Groenewold:1946prod,
title = {On the principles of elementary quantum mechanics},
journal = {Physica},
volume = {12},
pages = {405--460},
year = {1946},
doi = {10.1016/S0031-8914(46)80059-4},
author = {Groenewold, H. J.},
}

@book{Landi:1997ncg,
    author    = {Landi, G.},
    title     = {An Introduction to Noncommutative Spaces and Their Geometries},
    series    = {Lecture Notes in Physics Monographs},
    volume    = {51},
    year      = {1997},
    publisher = {Springer},
    doi       = {10.1007/3-540-14949-X},
}

@article{HI:2019new,
    author  = {Hollands, S. and Ishibashi, A.},
    title   = {News versus information},
    journal = {Class. Quantum Grav.},
    volume  = {36},
    year    = {2019},
    pages = {195001},
    doi = {10.1088/1361-6382/ab3c1e},
 }

@article{FV:2020m,
    author  = {Fewster, C. J. and Verch, R.},
    title   = {Quantum Fields and Local Measurements},
    journal = {Commun. Math. Phys.},
    volume = {378},
    pages = {851--889},
    year    = {2020},
    doi  = {10.1007/s00220-020-03800-6},
 }

@article{Andersson:2014defm,
    author  = {Andersson, A.},
    title   = {Operator Deformations in Quantum Measurement Theory},
    journal = {Lett. Math. Phys.},
    volume  = {104},
    year    = {2014},
    pages   = {415--430},
    doi = {10.1007/s11005-013-0672-z},
 }

@article{PPV:2011geod,
    author  = {Poisson, E. and Pound, A. and Vega, I.},
    title   = {The Motion of Point Particles in Curved Spacetime},
    journal = {Living Rev. Relativ.},
    volume  = {14},
    year    = {2011},
    number  = {7},
    doi = {10.12942/lrr-2011-7},
 }

@article{Hossenfelder:2013qg,
    author  = {Hossenfelder, S.},
    title   = {Minimal Length Scale Scenarios for Quantum Gravity},
    journal = {Living Rev. Relativ.},
    volume  = {16},
    year    = {2013},
    number  = {2},
    doi = {10.12942/lrr-2013-2},
 }

@article{DV:2024kod,
doi = {10.1088/1361-6382/ad51c3},
year = {2024},
volume = {41},
pages = {145008},
author = {Dorau, P. and Verch, R.},
title = {Kodama-like vector fields in axisymmetric spacetimes},
journal = {Class. Quantum Grav.},
}

@article{FGB:2021ql,
  title = {Asymptotic flatness and {H}awking quasilocal mass},
  author = {Faraoni, V. and Giusti, A. and Bean, T. F.},
  journal = {Phys. Rev. D},
  volume = {103},
  pages = {044026},
  year = {2021},
  doi = {10.1103/PhysRevD.103.044026},
}

@article{Kodama:1980og,
    author  = {Kodama, H.},
    title   = {Conserved Energy Flux for the Spherically Symmetric System and the Backreaction Problem in the Black Hole Evaporation},
    journal = {Prog. Theor. Phys.},
    volume  = {63},
    year    = {1980},
    pages   = {1217--1228},
    doi = {10.1143/PTP.63.1217},
}

@article{Hawking:1976paradox,
  title = {Breakdown of predictability in gravitational collapse},
  author = {Hawking, S. W.},
  journal = {Phys. Rev. D},
  volume = {14},
  pages = {2460--2473},
  year = {1976},
  doi = {10.1103/PhysRevD.14.2460},
}

@article{Page:1993paradox,
  title = {Information in black hole radiation},
  author = {Page, D. N.},
  journal = {Phys. Rev. Lett.},
  volume = {71},
  pages = {3743--3746},
  year = {1993},
  doi = {10.1103/PhysRevLett.71.3743},
}

@article{Mathur:2009paradox,
doi = {10.1088/0264-9381/26/22/224001},
year = {2009},
volume = {26},
pages = {224001},
author = {Mathur, S. D.},
title = {The information paradox: a pedagogical introduction},
journal = {Class. Quantum Grav.},
}

@article{Mathur:2005fuzz,
doi = {10.1002/prop.200410203},
year = {2005},
volume = {53},
pages = {793--827},
author = {Mathur, S. D.},
title = {The fuzzball proposal for black holes: an elementary review},
journal = {Fortschr. Phys.},
}

@article{RS:2019fuzz,
  title = {Critique of the fuzzball program},
  author = {Raju, S. and Shrivastava, P.},
  journal = {Phys. Rev. D},
  volume = {99},
  pages = {066009},
  year = {2019},
  doi = {10.1103/PhysRevD.99.066009},
}

@article{MP:2010qh,
    author  = {Moretti, V. and Pinamonti, N.},
    title   = {Black Hole Horizons and Thermodynamics: A Quantum Approach},
    journal = {Entropy},
    year    = {2010},
    volume = {12},
    number  = {7},
    pages = {1833--1854},
    doi = {10.3390/e12071833},
 }

@article{MP:2012scalim,
    author  = {Moretti, V. and Pinamonti, N.},
    title   = {State Independence for Tunnelling Processes Through Black Hole Horizons and {H}awking Radiation},
    journal = {Commun. Math. Phys.},
    year    = {2012},
    volume = {309},
    pages = {295–311},
    doi = {10.1007/s00220-011-1369-8},
 }

@article{Wieland:2017fock,
    author = {Wieland, W.},
    title = {Fock representation of gravitational boundary modes and the discreteness of the area spectrum},
    journal = {Ann. Henri Poincar\'e},
    volume = {18},
    number = {11},
    pages = {3695--3717},
    year = {2017},
    doi = {10.1007/s00023-017-0598-6},
}

@article{Bahns:2011qg,
    author = {Bahns, D. and Doplicher, S. and Fredenhagen, K. and Piacitelli, G.},
    title = {Quantum Geometry on Quantum Spacetime: Distance, Area and Volume Operators},
    journal = {Commun. Math. Phys.},
    volume = {308},
    pages = {567--589},
    year = {2011},
    doi = {10.1007/s00220-011-1358-y},
}

@article{Kimura:2001fuzzy,
    author = {Kimura, Y.},
    title = {Noncommutative Gauge Theories on Fuzzy Sphere and Fuzzy Torus from Matrix Model},
    journal = {Prog. Theor. Phys.},
    volume = {106},
    number = {2},
    pages = {445--469},
    year = {2001},
    doi = {10.1143/PTP.106.445},
}

@article{Kinoshita:2024kod,
  title = {Geometrical origin of the Kodama vector},
  author = {Kinoshita, S.},
  journal = {Phys. Rev. D},
  volume = {110},
  pages = {044056},
  year = {2024},
  doi = {10.1103/PhysRevD.110.044056},
}

@article{MS:1964mass,
  title = {Relativistic Equations for Adiabatic, Spherically Symmetric Gravitational Collapse},
  author = {Misner, C. W. and Sharp, D. H.},
  journal = {Phys. Rev.},
  volume = {136},
  pages = {B571--B576},
  year = {1964},
  doi = {10.1103/PhysRev.136.B571},
}

@article{HM:1966mass,
author = {Hernandez, W. C. and Misner, C. W.},
title = {Observer Time as a Coordinate in Relativistic Spherical Hydrodynamics},
journal = {Astrophys. J.},
volume = {143},
pages = {452},
year = {1966},
doi = {10.1086/148525},
}

@article{AV:2010kt,
  title = {Kodama time: {G}eometrically preferred foliations of spherically symmetric spacetimes},
  author = {Abreu, G. and Visser, M.},
  journal = {Phys. Rev. D},
  volume = {82},
  pages = {044027},
  year = {2010},
  doi = {10.1103/PhysRevD.82.044027},
}

@article{FH:1987scalim,
  title = {Generally covariant quantum field theory and scaling limits},
  author = {Fredenhagen, K. and Haag, R.},
  journal = {Commun. Math. Phys.},
  volume = {108},
  pages = {91--115},
  year = {1987},
  doi = {10.1007/BF01210704},
}

@article{HNS:1984scalim,
  title = {On Quantum Field Theory in Gravitational Background},
  author = {Haag, R. and Narnhofer, H. and Stein, U.},
  journal = {Commun. Math. Phys.},
  volume = {94},
  pages = {219--238},
  year = {1984},
  doi = {10.1007/BF01209302},
}

@article{Borchers:1992cpt,
  title = {The {CPT}-theorem in two-dimensional theories of local observables},
  author = {Borchers, H. J.},
  journal = {Commun. Math. Phys.},
  volume = {143},
  pages = {315--332},
  year = {1992},
  doi = {10.1007/BF02099011},
}

@article{SV:1996tomitaki,
  title = {Modular Inclusion, the {H}awking Temperature, and Quantum Field Theory in Curved Spacetime},
  author = {Summers, S. J. and Verch, R.},
  journal = {Lett. Math. Phys.},
  volume = {37},
  pages = {145--158},
  year = {1996},
  doi = {10.1007/BF00416017},
}

@article{HHW:1967kms,
  title = {On the equilibrium states in quantum statistical mechanics},
  author = {Haag, R. and Hugenholtz, N. M. and Winnink, M.},
  journal = {Commun. Math. Phys.},
  volume = {5},
  pages = {215--236},
  year = {1967},
  doi = {10.1007/BF01646342},
}

@article{MS:1959kms,
  title = {Theory of Many-Particle Systems. {I}},
  author = {Martin, P. C. and Schwinger, J.},
  journal = {Phys. Rev.},
  volume = {115},
  pages = {1342--1373},
  year = {1959},
  doi = {10.1103/PhysRev.115.1342},
}

@article{KW:1991hadamard,
title = {Theorems on the uniqueness and thermal properties of stationary, nonsingular, quasifree states on spacetimes with a bifurcate {K}illing horizon},
journal = {Physics Reports},
volume = {207},
number = {2},
pages = {49-136},
year = {1991},
doi = {10.1016/0370-1573(91)90015-E},
author = {Kay, B. S. and Wald, R. M.},
}

@article{Morette:1951det,
  title = {On the Definition and Approximation of {F}eynman's Path Integrals},
  author = {Morette, C.},
  journal = {Phys. Rev.},
  volume = {81},
  pages = {848--852},
  year = {1951},
  doi = {10.1103/PhysRev.81.848},
}

@article{VanVleck:1928det,
  title = {The Correspondence Principle in the Statistical Interpretation of Quantum Mechanics},
  author = {Van Vleck, J. H.},
  journal = {Proc. Natl. Acad. Sci. USA},
  volume = {14},
  pages = {178--188},
  year = {1928},
  doi = {10.1073/pnas.14.2.178},
}

@article{dWB:1960qftcs,
title = {Radiation damping in a gravitational field},
journal = {Annals of Physics},
volume = {9},
pages = {220-259},
year = {1960},
doi = {10.1016/0003-4916(60)90030-0},
author = {DeWitt, B. S. and Brehme, R. W.},
}

@article{TS:2021fuzz,
title = {Fuzzy field theories in the string modes formalism},
journal = {Proceedings of Science},
volume = {CORFU2021},
pages = {244},
year = {2022},
doi = {10.22323/1.406.0244},
author = {Tekel, J. and Steinacker, H.},
}

@article{AM:1982rel,
  title = {Positive Cones and {$L_p$}-Spaces for von {N}eumann Algebras},
  author = {Araki, H. and Masuda, T.},
  journal = {Publ. RIMS, Kyoto Univ.},
  volume = {18},
  pages = {339--411},
  year = {1982},
  doi = {10.2977/PRIMS/1195183577},
}

@article{HK:1964aqft,
doi = {10.1063/1.1704187},
year = {1964},
volume = {5},
pages = {848--861},
author = {Haag, R. and Kastler, D.},
title = {An Algebraic Approach to Quantum Field Theory},
journal = {J. Math. Phys.},
}

@article{GN:1943gns,
doi = {},
year = {1943},
volume = {54},
pages = {197--217},
author = {Gelfand, I. M. and Naimark, M. A.},
title = {On the imbedding of normed rings into the ring of operators in {H}ilbert space},
journal = {Matematiceskij Sbornik},
}

@article{Verch:1997pur,
doi = {10.1142/S0129055X97000233},
year = {1997},
volume = {9},
pages = {635--674},
number = {5},
author = {Verch, R.},
title = {Continuity of Symplectically Adjoint Maps and the Algebraic Structure of {H}adamard Vacuum Representations for Quantum Fields on Curved Spacetime},
journal = {Rev. Math. Phys.},
}

@article{Kubo:1957kms,
doi = {10.1143/JPSJ.12.570},
year = {1957},
volume = {12},
pages = {570--586},
author = {Kubo, R.},
title = {Statistical-Mechanical Theory of Irreversible Processes. {I}. {G}eneral Theory and Simple Applications to Magnetic and Conduction Problems},
journal = {J. Phys. Soc. Jpn.},
}

@article{Segal:1947gns,
doi = {},
year = {1947},
volume = {53},
pages = {73--88},
author = {Segal, I. E.},
title = {Irreducible representations of operator algebras},
journal = {Bull. Amer. Math. Soc.},
}

@book{Faraoni:2015horizons,
  author    = {Faraoni, V.},
  year      = {2015},
  title     = {Cosmological and Black Hole Apparent Horizons},
  publisher = {Springer},
  series    = {Lecture Notes in Physics},
  doi = {10.1007/978-3-319-19240-6},
}

@article{DM:2025sce,
  title = {From Quantum Relative Entropy to the Semiclassical {E}instein Equations},
  author = {Dorau, P. and Much, A.},
  journal = {Phys. Rev. Lett.},
  volume = {136},
  issue = {9},
  pages = {091602},
  year = {2026},
  doi = {10.1103/lmq8-nsty},
}

@book{BR:1981opalg2,
  author    = {Bratteli, O. and Robinson, D. W.},
  year      = {1981},
  title     = {Operator Algebras and Quantum Statistical Mechanics {II}},
  publisher = {Springer},
  edition   = {},
}

@book{Vaisman:1994poisson,
    author  = {Vaisman, I.},
    title   = {Lectures on the Geometry of Poisson Manifolds},
    series = {Progress in Mathematics},
    year    = {1994},
    publisher = {Birkhäuser},
    doi = {10.1007/978-3-0348-8495-2},
}

@book{Waldmann:2007poisson,
    author  = {Waldmann, S.},
    title   = {Poisson-Geometrie und Deformationsquantisierung},
    subtitle = {Eine Einführung},
    series = {Masterclass},
    year    = {2007},
    publisher = {Springer},
    doi = {10.1007/978-3-540-72518-3},
}

@book{Poisson:2004tool,
  author    = {Poisson, E.},
  year      = {2004},
  title     = {A Relativist's Toolkit. The Mathematics of Black-Hole Mechanics},
  publisher = {Cambridge University Press},
  edition   = {},
}

@book{Takesaki:1970tomita,
  author    = {Takesaki, M.},
  year      = {1970},
  title     = {Tomita's Theory of Modular Hilbert Algebras and its Applications},
  publisher = {Springer},
  series = {Lecture Notes in Mathematics},
  volume = {128},
  doi = {10.1007/BFb0065832},
}

\end{document}